%% file: main.tex
\documentclass[11pt,a4paper]{article}
\usepackage[utf8]{inputenc}
\usepackage[T1]{fontenc}
\usepackage{lmodern}
\usepackage[margin=2.5cm]{geometry}
\usepackage{amsmath,amssymb,amsthm,mathtools,bm}
\usepackage{graphicx}
\usepackage{rotating}
\usepackage{booktabs,multirow,tabularx,array}
\usepackage[font=small,labelfont=bf]{caption}
\usepackage{enumitem}
\usepackage{xcolor}
\usepackage{listings}
\usepackage[numbers,sort&compress]{natbib}
\usepackage{microtype}
\usepackage[colorlinks=true,linkcolor=blue!50!black,citecolor=blue!50!black,urlcolor=blue!50!black]{hyperref}
\usepackage[capitalise,noabbrev]{cleveref}

\newtheorem{theorem}{Theorem}[section]
\newtheorem{proposition}[theorem]{Proposition}
\newtheorem{lemma}[theorem]{Lemma}
\newtheorem{corollary}[theorem]{Corollary}
\theoremstyle{definition}
\newtheorem{definition}[theorem]{Definition}

\theoremstyle{remark}
\newtheorem{remark}[theorem]{Remark}

\newcommand{\R}{\mathbb{R}}
\newcommand{\E}{\mathbb{E}}
\newcommand{\Var}{\operatorname{Var}}
\newcommand{\Cov}{\operatorname{Cov}}
\newcommand{\tr}{\operatorname{tr}}
\newcommand{\dd}{\mathrm{d}}

\renewcommand{\L}{\mathcal{L}}
\renewcommand{\P}{\mathbb{P}}
\newcommand{\M}{\mathcal{M}}
\newcommand{\pkg}[1]{\texttt{#1}}

\title{Simulation-free multi-scale local inference for spatial point patterns: exact sampling laws, simultaneous thresholds over position and scale, and inhomogeneous null hypotheses}
\author{Mechack Kabanga Ntolo\\ {\small Institut Supérieur de Statistiques}\\ {\small\texttt{mkabanga09@gmail.com}}
\and Henock Mwanza Lubukayi\\ {\small Institut Supérieur de Statistiques}\\ {\small\texttt{mwanzahimo@gmail.com}}}
\date{December 2026}

\begin{document}
\maketitle

\input{sections/abstract}
\input{sections/s1_introduction}
\input{sections/s2_setting}
\input{sections/s3_sampling}
\input{sections/s4_simultaneous}
\input{sections/s5_finite}
\input{sections/s6_software}
\input{sections/s7_simulations}
\input{sections/s8_applications}
\input{sections/s9_discussion}
\input{sections/s10_conclusion}

\bibliographystyle{plainnat}
\bibliography{refs}

\appendix
\input{sections/appendix}

\end{document}

%% file: sections/abstract.tex
\begin{abstract}
\noindent
A previous paper \citep{mwanza2026} showed that the Tweedie--Miyasawa identities of empirical Bayes, applied exactly to the empirical measure of a point pattern, yield a field of local moments in Gaussian scale space and an inter-scale contrast whose level under complete spatial randomness (CSR) is available in closed form. The present paper develops these ideas into a complete inferential procedure that locates departures from a Poisson null hypothesis simultaneously over positions and scales, without Monte Carlo simulation.

We make five contributions. (i) We derive the sampling distribution of the inter-scale contrast: a local central limit theorem with closed-form centring, bias, variance and inter-scale correlation, together with an exact treatment of window edges by Campbell integrals restricted to the observation window. The analysis explains the type~I error of $0.070$ reported at nominal level $0.05$ in the earlier work: it is the Palm effect of retaining the evaluation point in its own neighbourhood, and a predicted shift of $0.43$ standard deviations is observed as $0.425$. (ii) We complement the contrast by an order-0 field, the kernel-weighted count, whose cumulants are exact. (iii) We control the family-wise error over position and log-scale by the expected Euler characteristic of excursion sets. We show that the induced metric turns the parameter space into a piece of hyperbolic space, which yields exact intrinsic volumes including curvature terms, compute the exact metric near window edges, and prove functional convergence of the Poisson fields to their Gaussian limits with an explicit rate. (iv) We extend the procedure to inhomogeneous Poisson null hypotheses with a log-linear intensity estimated by maximum likelihood, and correct for the estimation by projection on the model space. (v) We show that the order-2 field measures the curvature of the smoothed log-intensity, so that it detects rearrangements that leave the number of points unchanged, and that its sign separates concentrations from hollows. Finite-sample corrections are analytic.

In simulations the family-wise rejection rate lies between $2.7\,\%$ and $6.3\,\%$ for a nominal $5\,\%$, under CSR and under an estimated trend. Under a log-quadratic trend, the order-0 field detects $88$--$93\,\%$ of patterns with added clusters, against $18$--$38\,\%$ for the refitted inhomogeneous $K$-function and $55$--$58\,\%$ for Kulldorff's scan statistic. When points are rearranged into rings without changing their number, the order-2 field detects $98$--$100\,\%$ of patterns, against at most $7\,\%$ for the order-0 field, the $L$-function and quadrat counts, and $50\,\%$ for the scan statistic. Five real data sets from ecology, fire science and histology are analysed under both null hypotheses. The method is implemented in the open-source Python package \pkg{sdgd}, available on GitHub and PyPI.

\end{abstract}

%% file: sections/s1_introduction.tex
\section{Introduction}\label{sec:intro}

\subsection{Local inference for point patterns}

Spatial point patterns arise whenever events are recorded by their locations: trees in a forest plot, wildfire ignitions, cells in a tissue section, earthquake epicentres or galaxies. For such data the scientifically relevant question is seldom whether the pattern as a whole departs from complete spatial randomness. It is rather \emph{where} the departures are located, \emph{at which spatial scale} they occur, and \emph{of which kind} they are: an excess or a deficit of points, or a change in the local arrangement of points that leaves their number unchanged.

Classical summary statistics answer the first question but not the others. Ripley's $K$-function and its variants, the pair correlation function and nearest-neighbour distance distributions \citep{ripley1977,mollerwaagepetersen2004,baddeley2015} measure a global departure from the null model. Their calibration is usually obtained by Monte Carlo envelopes, which require between $99$ and several thousand simulated patterns per analysis \citep{myllymaki2017}. Local significance maps multiply this cost by the number of locations, or share simulations across locations at the price of conservative envelopes. Simulation-free calibrations exist for global statistics under CSR, notably the normal approximation of Ripley's statistic \citep{langmarcon2013} and tests based on the empirical characteristic function \citep{zengzimmerman2025}. For local detection, the reference procedure in practice is Kulldorff's circular scan statistic \citep{kulldorff1997}, calibrated by simulation, and its analytic counterparts for Poisson random fields \citep{zhang2014,picard2017}. Gaussian scale space, in which a signal is examined through its convolutions with Gaussian kernels of all widths, is a classical framework in image analysis \citep{lindeberg1994}. The maximum over position and scale of a Gaussian random field smoothed by a Gaussian kernel was studied by \citet{siegmundworsley1995}, and significance in scale space for density estimates by \citet{godtliebsen2002}.

\subsection{The first paper}

The first paper of this series \citep{mwanza2026} approached the problem from the side of empirical Bayes. Its starting point is the pair of Tweedie--Miyasawa identities \citep{robbins1956,miyasawa1961,efron2011}, which relate the mean and the covariance of a point configuration weighted by a Gaussian kernel to the gradient and the Hessian of the smoothed log-intensity. These identities hold exactly for atomic measures, so that they can be applied to the empirical measure of a pattern without density estimation and without a grid. The first paper established four results on this basis:
\begin{enumerate}[label=(\alph*),leftmargin=2em]
\item a rigidity theorem, according to which the Gaussian kernel is the only kernel for which the first identity holds for all atomic measures;
\item a bounded inter-scale contrast $M=\tanh\{\tfrac12\log(V_L/V_S)\}$, built from the traces of the local covariances at two scales, whose level under CSR is exactly $M_0=\tanh\log(\sigma_L/\sigma_S)$, independently of the intensity;
\item a contamination law, which gives the local covariance spectrum of a structure of dimension $m$ and width $w$ on a uniform background, and the associated detectability threshold;
\item a finite-sample guarantee for the resulting estimator of local dimension.
\end{enumerate}
These results were illustrated on Californian seismicity, on $10\,071$ galaxies of the Sloan Digital Sky Survey and on synthetic configurations. They provide the infrastructure on which the present paper builds.

\subsection{Scope of the present paper}

The first paper deliberately concentrated on the structure of the moment field and on a calibrated pointwise statistic. Several questions that are needed to turn the contrast into a complete inferential procedure were left for subsequent work, and some of them are listed in its own discussion. We address the following seven.

\begin{enumerate}[label=Q\arabic*.,leftmargin=2.5em]
\item \emph{Sampling distribution.} The closed-form level $M_0$ is a population quantity. The statistic computed from data is a ratio of random sums; its bias is corrected to second order in the first paper, but its variance and its distribution were not derived. The pointwise test therefore relied on the population level, and its measured type~I error was $0.070$ at nominal level $0.05$.
\item \emph{Multiplicity.} Pointwise maps were reported as fractions of flagged locations. A procedure that controls the error over all tested locations is needed to interpret such maps.
\item \emph{Range of scales.} The pair of scales was chosen by a data-driven rule. A procedure that tests a whole range of scales at once removes this choice from the inference.
\item \emph{Window edges.} Edges were handled by discarding a band of width $3\sigma_L$, which removes a substantial part of the window at large scales.
\item \emph{Inhomogeneous null hypotheses.} Most real patterns are inhomogeneous; under CSR a smooth trend alone leads to rejection everywhere, and a local map then mixes trend and local structure.
\item \emph{Power.} The comparison with competing procedures concerned the type~I error. A comparison of power with the $K$-function and with scan statistics is needed to position the method.
\item \emph{Blind directions of the contrast.} Proposition~3.2 of the first paper shows that the contrast is insensitive, to first order, to log-harmonic perturbations of the intensity, which include log-linear trends. A complementary statistic is needed for departures in these directions.
\end{enumerate}

\subsection{Contributions}

We keep the infrastructure of the first paper (Gaussian kernel, exact local moments, Tweedie--Miyasawa identities) and extend it to local, multi-scale and calibrated inference without simulation. Our contributions are the following.

\begin{enumerate}[label=\arabic*.,leftmargin=2em]
\item \textbf{Sampling law of the contrast} (\cref{thm:clt}). We prove a local central limit theorem for $Z=\tfrac12\log(V_L/V_S)$, with closed-form centring, bias, variance and inter-scale correlation $\rho_{SL}=\{2r/(1+r^2)\}^{d/2+2}$, where $r=\sigma_S/\sigma_L$. \Cref{cor:palm} shows that the type~I error of $0.070$ observed in the first paper is a Palm effect, caused by retaining the evaluation point in its own neighbourhood (Q1).
\item \textbf{Exact treatment of edges} (\cref{prop:edge}). All moments are Campbell integrals restricted to the window and are computed by fast Fourier transforms. No data are discarded (Q4).
\item \textbf{An order-0 field with exact cumulants} (\cref{prop:order0}). The kernel-weighted count complements the contrast in the directions where the latter is blind (Q7).
\item \textbf{A simultaneous threshold over position and scale} (\cref{thm:ec}). The maximum of each field over the space of positions and log-scales is controlled by the expected Euler characteristic of its excursion sets. The induced metric makes this space hyperbolic (\cref{prop:hyperbolic}); we derive the exact intrinsic volumes, the exact metric near window edges (\cref{prop:edgemetric}), and the functional convergence of the Poisson fields to their Gaussian limits with an explicit rate (\cref{thm:fclt}) (Q2 and Q3).
\item \textbf{Inhomogeneous null hypotheses} (\cref{prop:projection,prop:loglinear}). The Campbell formulae remain exact for an inhomogeneous Poisson process, and the effect of estimating a log-linear intensity is removed by projection on the model space (Q5).
\item \textbf{A geometric reading of the contrast} (\cref{prop:sign}). Through the Tweedie identity, the contrast measures the local curvature of the smoothed log-intensity. It detects rearrangements that preserve the number of points, and its sign separates concentrations from hollows.
\item \textbf{Analytic finite-sample corrections} (\cref{prop:finite,prop:cornish,prop:grid}). The second-order variance and skewness of the contrast are derived by a second-order delta method; the scope of the Cornish--Fisher correction for the maximum and the error of the parabolic refinement of a grid maximum are quantified.
\item \textbf{Evaluation and software} (\cref{sec:software,sec:simulations,sec:applications}). We report size and power against the $L$-function, quadrat counts, the refitted inhomogeneous $K$-function and Kulldorff's scan statistic, analyse five real data sets, and release the open-source Python package \pkg{sdgd} (Q6).
\end{enumerate}

\subsection{Outline}

\Cref{sec:setting} introduces the notation, the null hypotheses and the two fields, and recalls the results of the first paper that are used here. \Cref{sec:sampling} derives the pointwise sampling theory. \Cref{sec:simultaneous} develops the simultaneous threshold over position and scale, including the geometry of the parameter space and the functional limit theorem. \Cref{sec:finite} gives the finite-sample corrections. \Cref{sec:software} describes the algorithm and the \pkg{sdgd} package. \Cref{sec:simulations} reports the simulation study and \cref{sec:applications} the applications. \Cref{sec:discussion} discusses the relation to the first paper, the limitations of the method and future work. Detailed calculations are collected in the appendices.

%% file: sections/s2_setting.tex
\section{Setting, notation and background}\label{sec:setting}

\subsection{Data and null hypotheses}

We observe a finite point configuration $X=\{x_1,\dots,x_n\}$ in a bounded window $W\subset\R^d$. The theoretical results are stated for general $d$; all experiments use $d=2$. The window may be a non-convex polygon, possibly with holes and several connected components. Under the null hypothesis, $X$ is the restriction to $W$ of a Poisson process with intensity function $\lambda$. We consider two null hypotheses.

\begin{definition}[Null hypotheses]\label{def:null}
\begin{enumerate}[label=(\roman*),leftmargin=2em]
\item \emph{Homogeneous null (CSR).} $\lambda\equiv\rho$ is constant and is estimated by $\hat\rho=n/|W|$.
\item \emph{Inhomogeneous null.} $\log\lambda(y)=\theta^{\top}z(y)$, where $z=(z_1,\dots,z_p)$ is a vector of known functions (polynomials in the coordinates, spatial covariates) with $z_1\equiv1$, and $\theta\in\R^p$ is estimated by Poisson maximum likelihood.
\end{enumerate}
\end{definition}

We write $\Lambda(y)=\lambda(y)\,\mathbf 1_W(y)$ for the intensity restricted to the window. All expectations below are integrals against $\Lambda$, which accounts for the edges of the window exactly.

\subsection{Local moments}

For an evaluation point $x\in\R^d$ and a scale $\sigma>0$, let $u_j=x_j-x$ and $w_j=w_\sigma(u_j)$, where
\begin{equation}\label{eq:kernel}
w_\sigma(u)=\exp\!\Big(-\frac{|u|^2}{2\sigma^2}\Big)\,\mathbf 1\{|u|\le\tau\sigma\}
\end{equation}
is the Gaussian kernel truncated at radius $\tau\sigma$; we use $\tau=3$ throughout. The local moments are the three sums
\begin{equation}\label{eq:moments}
B_\sigma(x)=\sum_j w_j,\qquad D_\sigma(x)=\sum_j w_j\,u_j,\qquad A_\sigma(x)=\sum_j w_j\,|u_j|^2,
\end{equation}
and the trace of the locally weighted covariance is
\begin{equation}\label{eq:V}
V_\sigma(x)=\frac{A_\sigma(x)}{B_\sigma(x)}-\frac{|D_\sigma(x)|^2}{B_\sigma(x)^2}.
\end{equation}
This is the quantity $V_\sigma=\tr\Sigma_\sigma$ of the first paper. In the present paper it is evaluated at the nodes of a regular grid in $W$ rather than at the points of the pattern; the reason for this choice is given in \cref{cor:palm}.

\subsection{The two fields}

\begin{definition}[Order-0 field]\label{def:T0}
The order-0 field is the weighted count standardised by its exact null moments,
\begin{equation}\label{eq:T0}
T_0(x,\sigma)=\frac{B_\sigma(x)-m_0(x,\sigma)}{\sqrt{v_0(x,\sigma)}},\qquad
m_0=\int w_\sigma(y-x)\,\Lambda(y)\,\dd y,\quad v_0=\int w_\sigma^2(y-x)\,\Lambda(y)\,\dd y,
\end{equation}
followed by the Cornish--Fisher correction of \cref{sec:finite}.
\end{definition}

The order-0 field answers the question whether there are more or fewer points around $x$ than expected at scale $\sigma$.

\begin{definition}[Order-2 field]\label{def:T2}
For a fixed ratio $r=\sigma_S/\sigma_L\in(0,1)$ ($r=1/2$ throughout) and $\sigma=\sigma_S$, let
\begin{equation}\label{eq:Z}
Z(x,\sigma)=\frac12\log\frac{V_{\sigma/r}(x)}{V_\sigma(x)},\qquad
T_2(x,\sigma)=\frac{Z(x,\sigma)-Z_0(x,\sigma)-\beta(x,\sigma)}{s_Z(x,\sigma)},
\end{equation}
where the centring $Z_0$, the bias $\beta$ and the scale $s_Z$ are given by \cref{thm:clt} in closed form and by \cref{prop:edge} in general.
\end{definition}

The statistic $Z$ is the argument of the hyperbolic tangent in the first paper, $M=\tanh Z$. Working with $Z$ rather than $M$ is convenient for the asymptotic theory, because $Z$ is unbounded and is a smooth function of the local sums, so that the delta method applies directly. Since $\tanh$ is strictly increasing, tests based on $M$ and on $Z$ are equivalent. The order-2 field answers the question whether the local dispersion of the points changes between the scales $\sigma$ and $\sigma/r$ as it does under the null hypothesis.

\subsection{Parameter space}

Both fields are indexed by $(x,s)$ with $s=\log\sigma\in[s_0,s_1]$. The range of scales is fixed before the structure of the pattern is examined: $\sigma_{\min}=e^{s_0}$ is the scale at which the expected effective number of points
\begin{equation}\label{eq:Neff}
N_\sigma=\rho\,(4\pi\sigma^2)^{d/2}
\end{equation}
equals $40$, and $\sigma_{\max}=e^{s_1}$ is one tenth of the smallest side of the bounding box of $W$. This range depends on $n$ and $W$ only, not on the arrangement of the points. The parameter space is
\begin{equation}\label{eq:M}
\M=\{(x,s):\ x\in W_s,\ s\in[s_0,s_1]\},
\end{equation}
where $W_s\subseteq W$ is the set of grid locations at which the field is defined at scale $e^s$, namely those with expected effective number of points at least $30$.

\subsection{Results of the first paper used here}

\paragraph{Tweedie--Miyasawa identities.} For the untruncated Gaussian kernel $K_\sigma$ and any intensity measure $\lambda$ with $L_\sigma=K_\sigma*\lambda$, the locally weighted mean $\mu_\sigma$ and covariance $\Sigma_\sigma$ satisfy \citep[Proposition~2.1]{mwanza2026}
\begin{equation}\label{eq:tweedie}
\mu_\sigma(x)-x=\sigma^2\nabla\log L_\sigma(x),\qquad \Sigma_\sigma(x)=\sigma^2 I+\sigma^4 H(\log L_\sigma)(x),
\end{equation}
where $H$ denotes the spatial Hessian. Taking traces, $V_\sigma=d\sigma^2+\sigma^4\Delta\log L_\sigma$. We use this identity for the invariance of the contrast under log-linear trends (\cref{prop:loglinear}) and for the interpretation of its sign (\cref{prop:sign}).

\paragraph{Population level.} Under CSR, without truncation and away from the boundary, $\E V_\sigma=d\sigma^2$ to first order, so that the population level of the contrast is $Z_0=\log(\sigma_L/\sigma_S)=-\log r$ \citep[Theorem~3.1]{mwanza2026}. With truncation and near the boundary, $Z_0$ is no longer constant; \cref{prop:edge} computes it exactly.

\paragraph{Effective number of points.} The first paper introduces $N_{\mathrm{eff}}=(\sum_j w_j)^2/\sum_j w_j^2$. Under CSR and away from the boundary its expectation is $N_\sigma$ in \eqref{eq:Neff}, the quantity used throughout this paper.

The contamination law, the detectability threshold and the estimator of local dimension of the first paper remain valid and complementary; they concern classification rather than testing and are not used here, except for the contamination profile in the proof of \cref{prop:sign}.

\begin{figure}[t]
\centering
\includegraphics[width=\textwidth]{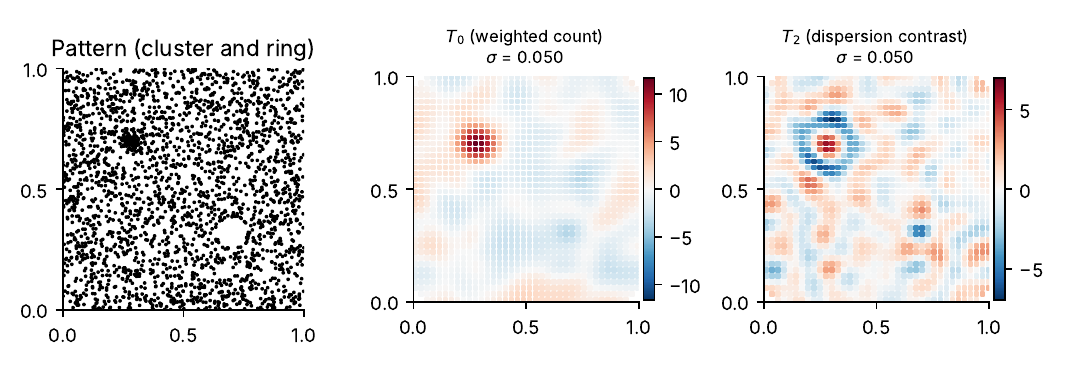}
\caption{The two fields on a simulated pattern in the unit square: CSR background of intensity $2500$, one Gaussian cluster of $90$ points centred at $(0.28,0.70)$, and one ring obtained by moving the points of a disc of radius $0.07$ centred at $(0.70,0.32)$ onto its boundary circle. Centre: the order-0 field $T_0$ detects the excess of points of the cluster. Right: the order-2 field $T_2$ is positive inside the cluster (concentration) and negative inside the ring, where the number of points is unchanged but the local dispersion increases. The family-wise $p$-values are $7\times10^{-37}$ (order~0) and $2\times10^{-10}$ (order~2).}
\label{fig:fields}
\end{figure}

%% file: sections/s3_sampling.tex
\section{Pointwise sampling theory}\label{sec:sampling}

\subsection{Exact moments of local sums}

All results of this section rest on the following classical property of Poisson processes.

\begin{proposition}[Cumulants of local sums]\label{prop:campbell}
Let $X$ be a Poisson process with locally integrable intensity $\Lambda$ vanishing outside $W$. For bounded measurable functions $f,g$ and every integer $k\ge1$,
\[
\E\Big[\sum_j f(x_j)\Big]=\int f\Lambda,\qquad
\Cov\Big(\sum_j f(x_j),\sum_j g(x_j)\Big)=\int fg\,\Lambda,\qquad
\kappa_k\Big(\sum_j f(x_j)\Big)=\int f^k\Lambda,
\]
where $\kappa_k$ denotes the $k$-th cumulant.
\end{proposition}

\begin{proof}
The Laplace functional of the Poisson process gives $\log\E\exp\{t\sum_j f(x_j)\}=\int(e^{tf}-1)\Lambda$. The coefficient of $t^k/k!$ in its expansion is $\int f^k\Lambda$. The covariance follows in the same way from the joint functional of $tf+sg$.
\end{proof}

We apply \cref{prop:campbell} to the sums \eqref{eq:moments} at the two scales $\sigma$ and $\sigma/r$, with $f(y)=w_\sigma(y-x)$, $w_\sigma(y-x)(y-x)$ and $w_\sigma(y-x)|y-x|^2$. All expectations, variances and covariances of these sums are therefore exact integrals against $\Lambda$, at the boundary as in the interior, and in the homogeneous as in the inhomogeneous case. We collect the $2(d+2)$ sums in a vector
\[
S(x,\sigma)=\big(B_\sigma,D_\sigma,A_\sigma,B_{\sigma/r},D_{\sigma/r},A_{\sigma/r}\big)(x),
\]
with mean $\mu=\E S$ and covariance $\Gamma=\Cov S$; for $d=2$, $S$ has eight components.

\subsection{Sampling law of the inter-scale contrast}

We first consider the configuration in which closed forms are available: homogeneous intensity $\rho$, untruncated kernel ($\tau\to\infty$), and an evaluation point whose distance to the boundary is large compared with $\sigma/r$. Write $N_S=\rho(4\pi\sigma_S^2)^{d/2}$, $N_L=\rho(4\pi\sigma_L^2)^{d/2}=N_S\,r^{-d}$ and
\begin{equation}\label{eq:kappa}
\kappa=\frac{d+2}{4d},\qquad \rho_{SL}=\Big(\frac{2r}{1+r^2}\Big)^{d/2+2}.
\end{equation}

\begin{theorem}[Sampling law of the contrast]\label{thm:clt}
Under the assumptions above, as $\rho\to\infty$ with $\sigma_S$, $r$ and $x$ fixed,
\[
\frac{Z-Z_0-\beta}{s_Z}\ \xrightarrow{\ d\ }\ \mathcal N(0,1),
\]
with
\begin{equation}\label{eq:clt}
Z_0=-\log r,\qquad \beta=\frac{\kappa}{4}\Big(\frac1{N_S}-\frac1{N_L}\Big),\qquad
s_Z^2=\frac{\kappa}{4}\Big(\frac1{N_S}+\frac1{N_L}-\frac{2\rho_{SL}}{\sqrt{N_SN_L}}\Big),
\end{equation}
where the neglected terms are of order $N_S^{-2}$ for the centring and for the variance. In particular $\Var(V_\sigma)/(\E V_\sigma)^2=\kappa/N_\sigma\,\{1+O(N_\sigma^{-1})\}$, which recovers equation~(6) of the first paper, and $\operatorname{corr}(\log V_S,\log V_L)\to\rho_{SL}$.
\end{theorem}

\begin{proof}
\emph{(i) Joint normality.} The vector $S$ is a linear statistic of a Poisson process. By \cref{prop:campbell} its cumulants of order $k$ are $\rho$ times integrals of products of kernel functions, so that its standardised cumulants of order $k\ge3$ are $O(\rho^{1-k/2})$ and vanish as $\rho\to\infty$. Hence $S$ is asymptotically normal with mean $\mu$ and covariance $\Gamma$.

\emph{(ii) Linearisation of $V$.} In the interior, $\E D=0$ by symmetry and $\E A=d\sigma^2\,\E B$, since $\int w_\sigma(u)|u|^2\dd u=d\sigma^2\int w_\sigma(u)\dd u$. Writing $\delta$ for deviations from expectations,
\[
\frac{\delta V_\sigma}{\E V_\sigma}=\sum_j\varphi_\sigma(u_j)-\E\Big[\sum_j\varphi_\sigma(u_j)\Big]+O_P(N_\sigma^{-1}),\qquad
\varphi_\sigma(u)=\frac{w_\sigma(u)\,(|u|^2-d\sigma^2)}{d\sigma^2\,\E B_\sigma}.
\]
The term in $D$ contributes only at second order, because $|D|^2/B^2$ is quadratic in a centred vector.

\emph{(iii) Variance.} By \cref{prop:campbell}, $\Var(\delta V_\sigma/\E V_\sigma)=\rho\int\varphi_\sigma^2$. Under the density proportional to $w_\sigma^2$, which is Gaussian with variance $\sigma^2/2$ per coordinate, $|u|^2$ has mean $d\sigma^2/2$ and variance $d\sigma^4/2$. Therefore $\int w_\sigma^2(|u|^2-d\sigma^2)^2=(\pi\sigma^2)^{d/2}\,d(d+2)\sigma^4/4$, and
\[
\Var\Big(\frac{\delta V_\sigma}{\E V_\sigma}\Big)=\frac{d+2}{4d}\,\frac{(\pi\sigma^2)^{d/2}}{\rho\,(2\pi\sigma^2)^d}=\frac{\kappa}{N_\sigma}.
\]

\emph{(iv) Inter-scale covariance.} The product $w_{\sigma_S}w_{\sigma_L}$ is Gaussian with variance $\sigma_S^2/(1+r^2)$ per coordinate. The calculation of \cref{app:clt} gives $\Cov(\delta V_S/\E V_S,\delta V_L/\E V_L)=\rho_{SL}\,\kappa/\sqrt{N_SN_L}$.

\emph{(v) Bias.} A second-order expansion of $A/B$ and of $|D|^2/B^2$ shows that their biases of order $N^{-1}$ cancel exactly (\cref{app:clt}): $\E[A/B]-\E A/\E B=d\sigma^2/(2N_\sigma)$ and $\E[|D|^2/B^2]=d\sigma^2/(2N_\sigma)+O(N_\sigma^{-2})$. Hence $\E V_\sigma=d\sigma^2+O(N_\sigma^{-2})$. The only bias of order $N^{-1}$ comes from the logarithm, $\E\log V_\sigma=\log(d\sigma^2)-\kappa/(2N_\sigma)+O(N_\sigma^{-2})$, and therefore $\E Z=-\log r+\tfrac{\kappa}{4}(N_S^{-1}-N_L^{-1})+O(N_S^{-2})$.

\emph{(vi) Conclusion.} $Z=\tfrac12\log V_L-\tfrac12\log V_S$ is a smooth function of $S$. The delta method gives asymptotic normality with variance $\tfrac14\{\kappa/N_S+\kappa/N_L-2\rho_{SL}\kappa/\sqrt{N_SN_L}\}=s_Z^2$.
\end{proof}

For $d=2$ and $r=1/2$, $\kappa=1/2$, $\rho_{SL}=0.8^3=0.512$ and $s_Z=0.304/\sqrt{N_S}$; for $r=1/3$, the ratio used in the pointwise experiments of \cref{sec:sim:pointwise}, $\rho_{SL}=0.6^3=0.216$ and $s_Z=0.348/\sqrt{N_S}$. \Cref{tab:constants} compares the closed forms with the numerical evaluation of \cref{prop:edge} for kernels truncated at $\tau=50$ (numerically untruncated) and $\tau=3$. The closed forms are recovered to four decimals at $\tau=50$. The truncation at $\tau=3$ lowers the inter-scale correlation and raises $s_Z$ by about $2\,\%$; these effects are accounted for by \cref{prop:edge}.

\begin{table}[t]
\centering
\caption{Constants of \cref{thm:clt} at an interior point under CSR, $r=1/3$: closed form (untruncated kernel) against the numerical evaluation of \cref{prop:edge} for kernels truncated at $\tau=50$ and $\tau=3$.}
\label{tab:constants}
\small
\begin{tabular}{rrr ccc ccc ccc}
\toprule
& & & \multicolumn{3}{c}{$\operatorname{corr}(\log V_S,\log V_L)$} & \multicolumn{3}{c}{$s_Z$} & \multicolumn{3}{c}{$\beta$} \\
\cmidrule(lr){4-6}\cmidrule(lr){7-9}\cmidrule(lr){10-12}
$d$ & $\rho$ & $N_S$ & closed & $\tau{=}50$ & $\tau{=}3$ & closed & $\tau{=}50$ & $\tau{=}3$ & closed & $\tau{=}50$ & $\tau{=}3$\\
\midrule
2 & 3\,162 & 35.8 & 0.2160 & 0.2160 & 0.1892 & 0.0581 & 0.0581 & 0.0593 & 0.00311 & 0.00313 & 0.00383\\
3 & 20\,000 & 57.0 & 0.1673 & 0.1673 & 0.1369 & 0.0422 & 0.0422 & 0.0429 & 0.00176 & 0.00177 & 0.00258\\
\bottomrule
\end{tabular}
\end{table}

\begin{corollary}[Palm effect of the evaluation point]\label{cor:palm}
If $Z$ is evaluated at a point $x_i$ of the pattern and $x_i$ is retained in its own neighbourhood, the null distribution changes. By the Slivnyak--Mecke theorem, the Palm distribution of a Poisson process at one of its points is that of the process with this point added. The added point contributes $w(0)=1$ to $B$ and $0$ to $A$ and $D$, which multiplies $V_\sigma$ by approximately $1-1/\E B_\sigma$. The contrast is shifted by
\[
\Delta Z\approx\frac12\Big(\frac1{\E B_S}-\frac1{\E B_L}\Big)=\frac{2^{d/2-1}(1-r^d)}{N_S},
\]
that is, by $\Delta Z/s_Z\approx c_r/\sqrt{N_S}$ standard deviations, with $c_r=2.47$ for $d=2$ and $r=1/2$, and $c_r=2.56$ for $r=1/3$.
\end{corollary}

\begin{proof}
See \cref{app:palm}.
\end{proof}

In the configuration of \cref{sec:sim:pointwise} ($d=2$, $r=1/3$, $N_S=35.8$), the predicted shift is $0.43$ standard deviations with the closed-form $s_Z$, and $0.42$ with the truncated kernel. The simulation gives $0.425$ and a rejection rate of $0.069$ at level $0.05$, against $0.054$ when the point is removed. This is the value $0.070$ reported in the first paper, to the third decimal. The remedy is simple: evaluate the field at grid nodes, as we do throughout, or remove the evaluated point from its neighbourhood.

\subsection{The order-0 field}

\begin{proposition}[Exact cumulants of the weighted count]\label{prop:order0}
Under either null hypothesis, $\kappa_k\{B_\sigma(x)\}=\int w_\sigma^k(y-x)\Lambda(y)\dd y$ for all $k\ge1$. In particular $T_0$ in \eqref{eq:T0} has mean $0$ and variance $1$ exactly, and skewness
\begin{equation}\label{eq:gamma0}
\gamma_0(x,\sigma)=\frac{\int w_\sigma^3\Lambda}{(\int w_\sigma^2\Lambda)^{3/2}},
\end{equation}
which equals $\gamma_0=(4/3)^{d/2}N_\sigma^{-1/2}$ under CSR in the interior, that is $1.333/\sqrt{N_\sigma}$ for $d=2$.
\end{proposition}

\begin{proof}
Apply \cref{prop:campbell} with $f=w_\sigma$. Under CSR in the interior, $\int w_\sigma^k=(2\pi\sigma^2/k)^{d/2}$, so that $\gamma_0=\rho(2\pi\sigma^2/3)^{d/2}/\{\rho(\pi\sigma^2)^{d/2}\}^{3/2}=\rho^{-1/2}(2/3)^{d/2}(\pi\sigma^2)^{-d/4}$. Substituting $\rho^{-1/2}=N_\sigma^{-1/2}(4\pi\sigma^2)^{d/4}$ gives $\gamma_0=(2/3)^{d/2}4^{d/4}N_\sigma^{-1/2}=(4/3)^{d/2}N_\sigma^{-1/2}$.
\end{proof}

Since the skewness is known exactly, the Cornish--Fisher correction of the order-0 field (\cref{sec:finite}) contains no empirical constant.

\subsection{Exact treatment of edges and general intensities}

\begin{proposition}[Centring, bias and scale at every point]\label{prop:edge}
Let $Z=g(S)$ with $g$ the smooth map defined by \eqref{eq:V} and \eqref{eq:Z}. Under a Poisson null hypothesis with arbitrary intensity $\Lambda$, with truncation $\tau$ and at any distance from the boundary,
\begin{equation}\label{eq:delta}
Z_0=g(\mu),\qquad \beta=\tfrac12\tr\{\nabla^2g(\mu)\,\Gamma\},\qquad s_Z^2=\nabla g(\mu)^{\top}\,\Gamma\,\nabla g(\mu),
\end{equation}
where $\mu=\E S$ and $\Gamma=\Cov S$ are the Campbell integrals of \cref{prop:campbell}. Each of these integrals is the correlation of $\Lambda$ with a kernel of the form monomial in $u$ $\times$ Gaussian: the kernels $w_\sigma u^{\alpha}$ for the means, $w_\sigma^2u^{\alpha}$ for the covariances at one scale, and $w_\sigma w_{\sigma/r}u^{\alpha}$ for the covariances between the two scales, with $|\alpha|\le4$. On a grid of mesh $h$, each is computed by one fast Fourier transform (\cref{app:campbell}).
\end{proposition}

\begin{proof}
\Cref{prop:campbell} gives $\mu$ and $\Gamma$ exactly. Joint asymptotic normality and the delta method apply as in the proof of \cref{thm:clt}, without closed forms.
\end{proof}

\Cref{thm:clt} is the special case of \cref{prop:edge} in which the integrals have closed forms. In practice we always use \cref{prop:edge}, which corrects simultaneously for the boundary ($\Lambda=0$ outside $W$), the truncation and the inhomogeneity, without discarding any data.

\subsection{Inhomogeneous null hypotheses with estimated intensity}

Under the inhomogeneous null hypothesis, \cref{prop:edge} applies unchanged with $\Lambda=\lambda\mathbf 1_W$: the same convolutions and the same code are used, and no simulation is needed. It remains to account for the fact that $\lambda$ is estimated from the same data.

\begin{proposition}[Effect of the estimated intensity on the order-0 field]\label{prop:projection}
Let $\log\lambda_\theta=\theta^{\top}z$ and let $\hat\theta$ be the Poisson maximum likelihood estimator. Let $I=\int zz^{\top}\Lambda$ be the Fisher information and $b(x,\sigma)=\int w_\sigma(y-x)\,z(y)\,\Lambda(y)\dd y$. Then, to first order,
\begin{equation}\label{eq:projection}
\Var\Big\{B_\sigma(x)-\int w_\sigma(y-x)\,\Lambda_{\hat\theta}(y)\,\dd y\Big\}=\int w_\sigma^2\Lambda-b^{\top}I^{-1}b.
\end{equation}
\end{proposition}

\begin{proof}
The score is $U=\sum_j z(x_j)-\int z\Lambda$, and $\hat\theta-\theta=I^{-1}U+o_P(n^{-1/2})$. Hence $\int w\Lambda_{\hat\theta}-\int w\Lambda_\theta=b^{\top}(\hat\theta-\theta)+o_P(n^{-1/2})=b^{\top}I^{-1}U+o_P(n^{-1/2})$. By \cref{prop:campbell}, $\Var B=\int w^2\Lambda$, $\Cov(B,U)=\int wz\Lambda=b$ and $\Var U=I$. Therefore $\Var(B-b^{\top}I^{-1}U)=\int w^2\Lambda-2b^{\top}I^{-1}b+b^{\top}I^{-1}II^{-1}b=\int w^2\Lambda-b^{\top}I^{-1}b$.
\end{proof}

The right-hand side of \eqref{eq:projection} is the variance of smoothed residuals of a fitted Poisson model \citep{baddeley2005,baddeley2008}, used here inside a simultaneous test over position and scale. The $p$ components of $b$ require $p$ additional convolutions. The effect is not negligible: on $98\,580$ values simulated under an estimated log-quadratic trend, the standard deviation of $T_0$ is $0.971$ without the correction, $1.017$ with it, and $1.004$ when the true intensity is used. Under CSR the same correction applies with $z\equiv1$; it removes $(\int w)^2\rho/|W|$ from the variance, which matters at large scales.

\begin{proposition}[Invariance of the contrast under log-linear trends]\label{prop:loglinear}
If $\lambda(y)=\exp(a+b^{\top}y)$ on $\R^d$, then for the untruncated kernel $\Sigma_\sigma(x)=\sigma^2I$ for all $x$ and $\sigma$. The population level of the contrast is therefore $Z_0=-\log r$, as under CSR; only the effective number of points $N_\sigma(x)$ varies with $x$.
\end{proposition}

\begin{proof}
$L_\sigma(x)=\int K_\sigma(x-y)e^{a+b^{\top}y}\dd y=e^{a+b^{\top}x+\sigma^2|b|^2/2}$, so that $\log L_\sigma$ is affine in $x$ and $H(\log L_\sigma)=0$. The Tweedie identity \eqref{eq:tweedie} gives $\Sigma_\sigma=\sigma^2I$.
\end{proof}

This is the harmonic blind direction identified in Proposition~3.2 of the first paper, seen from another angle: an intensity gradient does not shift the contrast. It does, however, change its variance. If the constants of CSR are retained, the order-2 test rejects wrongly under a strong gradient ($100\,\%$ of patterns under $\log\lambda=2.5\,x$, \cref{sec:sim:inhom}). With the inhomogeneous constants of \cref{prop:edge}, it recovers its level.

\subsection{What the order-2 field measures}

By the Tweedie identity, $\E V_\sigma\approx d\sigma^2+\sigma^4\Delta\log L_\sigma$. To first order in $\sigma^2\Delta\log L_\sigma/d$,
\begin{equation}\label{eq:curvature}
\E Z-Z_0\approx\frac1{2d}\big\{\sigma_L^2\,\Delta\log L_{\sigma_L}(x)-\sigma_S^2\,\Delta\log L_{\sigma_S}(x)\big\}.
\end{equation}
The order-2 field therefore compares the curvature of the smoothed log-intensity at two scales. The following proposition makes its sign explicit for a local structure.

\begin{proposition}[Sign of the contrast on a local structure]\label{prop:sign}
Consider a homogeneous background of intensity $\rho_b$ to which an isotropic Gaussian perturbation centred at $x$, of width $w$ and relative amplitude $c_0$, is added ($c_0>0$: concentration; $-1<c_0<0$: hollow). To first order in $c_0$, if $\sigma_S>w\sqrt{2/d}$, then at the centre of the structure
\[
\operatorname{sign}(\E Z-Z_0)=\operatorname{sign}(c_0).
\]
\end{proposition}

\begin{proof}
$L_\sigma(x+v)=\rho_b[1+c(\sigma)\exp\{-|v|^2/(2(w^2+\sigma^2))\}]$ with $c(\sigma)=c_0\{w^2/(w^2+\sigma^2)\}^{d/2}$, which is the contamination profile of the first paper (its equation~10). At the centre, $\Delta\log L_\sigma=-\{d/(w^2+\sigma^2)\}\,c(\sigma)/\{1+c(\sigma)\}$. To first order in $c_0$, $\sigma^2\Delta\log L_\sigma=-d\,c_0\,h(\sigma^2/w^2)$ with $h(t)=t/(1+t)^{1+d/2}$. Hence $\E Z-Z_0\approx(c_0/2)\{h(t_S)-h(t_L)\}$ with $t_L=t_S/r^2>t_S$. The function $h$ is strictly decreasing for $t>2/d$, since its derivative has the sign of $1-td/2$. If $t_S>2/d$, then $h(t_S)>h(t_L)$ and the sign is that of $c_0$.
\end{proof}

\begin{figure}[t]
\centering
\includegraphics[width=0.95\textwidth]{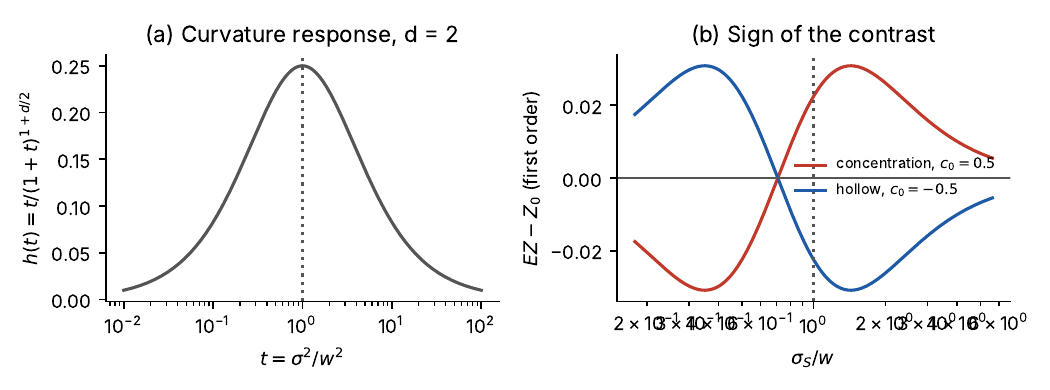}
\caption{\Cref{prop:sign}. (a) The curvature response $h(t)=t/(1+t)^{1+d/2}$ for $d=2$; it is decreasing for $t>2/d$ (dotted line). (b) First-order value of $\E Z-Z_0$ at the centre of a Gaussian structure of width $w$, as a function of $\sigma_S/w$, for $r=1/2$: positive for a concentration and negative for a hollow beyond $\sigma_S/w=\sqrt{2/d}$.}
\label{fig:sign}
\end{figure}

A concentration narrower than the tested scales reduces the local dispersion more at the small scale than at the large one, and $T_2>0$; a hollow, for instance the interior of a ring, has the opposite effect and $T_2<0$ (\cref{fig:sign}). A filament, a concentration of dimension one, behaves as a concentration. This prediction is confirmed without exception in the simulations of \cref{sec:sim:shapes}. It has a practical consequence: a local rearrangement that preserves the number of points changes the curvature without changing the count, so that the order-2 field detects it where the order-0 field does not.

%% file: sections/s4_simultaneous.tex
\section{Simultaneous inference over position and scale}\label{sec:simultaneous}

A local map tests thousands of pairs $(x,\sigma)$. To control the family-wise error rate over all of them, we control the distribution of the maximum of $|T|$ over the parameter space $\M$ of \eqref{eq:M}. This section establishes the threshold for the Gaussian limit of each field (\cref{thm:ec}), computes the geometric quantities it requires (\cref{prop:metric,prop:hyperbolic,prop:edgemetric,prop:trendmetric}), and justifies the Gaussian approximation for Poisson data (\cref{thm:fclt}).

\subsection{The induced metric}

For a centred field $T$ of unit variance and class $C^1$ on $\M$, the \emph{induced metric} is the Riemannian metric $\Omega(v)=\Var\{\nabla T(v)\}$, $v=(x,s)$; we write $\Omega$ rather than the usual $\Lambda$ of \citet{adler2007}, which denotes the intensity here. Its role in the Euler characteristic heuristic is that of the second spectral moment of a stationary process: it measures how fast the field decorrelates.

\begin{proposition}[Induced metric under CSR]\label{prop:metric}
Under CSR, in the interior and for the untruncated kernel, the Gaussian limits of $T_0$ and $T_2$ are centred fields of unit variance whose induced metric in the coordinates $(x,s)$ is
\begin{equation}\label{eq:metric}
\Omega=\operatorname{diag}\Big(\frac{c_x}{\sigma^2},\dots,\frac{c_x}{\sigma^2},\,c_s\Big),
\end{equation}
with constants $c_x$ and $c_s$ that depend neither on $x$, nor on $\sigma$, nor on $\rho$. For the order-0 field, $c_x=1/2$ and $c_s=d/2$. For the order-2 field with $d=2$, $c_x=1.7431$ and $c_s=5.9945$ when $r=1/2$, and $c_x=1.525$ and $c_s=4.142$ when $r=1/3$.
\end{proposition}

\begin{proof}
Each field is asymptotically $\sum_j\psi_{x,s}(x_j)$ minus its expectation, with $\psi$ normalised so that $\rho\int\psi^2=1$. By \cref{prop:campbell}, $\Var(\partial T)=\rho\int(\partial\psi)^2$ and $\Cov(T,\partial T)=\rho\int\psi\,\partial\psi=\tfrac12\partial(\rho\int\psi^2)=0$. Invariance under translations and under changes of scale (the Campbell integrals are homogeneous in $\sigma$ under CSR) gives the diagonal form with fixed constants. For the order-0 field, $\psi=w_\sigma/\|w_\sigma\|$. Its derivative with respect to $x_1$ is $\psi\,u_1/\sigma^2$; under the density proportional to $w_\sigma^2$, Gaussian with variance $\sigma^2/2$ per coordinate, $\E[u_1^2]/\sigma^4=1/(2\sigma^2)$, hence $c_x=1/2$. Its derivative with respect to $s=\log\sigma$ is $\psi\,(|u|^2/\sigma^2-d/2)$, and $|u|^2/\sigma^2$ is distributed as $\tfrac12\chi^2_d$ under this density, with mean $d/2$ and variance $d/2$, hence $c_s=d/2$. For the order-2 field, $\psi$ is proportional to $\varphi_{\sigma/r}-\varphi_\sigma$, the influence function of the proof of \cref{thm:clt}. The integrals of the squares of its derivatives in $x_1$ and in $s$ are explicit Gaussian integrals, which we evaluate by quadrature with step $0.01\,\sigma$ on $[-12\sigma/r,12\sigma/r]$.
\end{proof}

For the order-0 field we recover the constants of \citet{siegmundworsley1995} for a field smoothed by a Gaussian kernel. The constants of the order-2 field are new. They can be checked directly on simulated patterns: the correlation between grid neighbours at distance $0.5\,\sigma$ is $\exp(-c_x/8)=0.80$ for the order-2 field (measured $0.79$) and $0.94$ for the order-0 field (measured $0.94$); between neighbouring scales separated by $\Delta=\log2/4$, it is $\exp(-c_s\Delta^2/2)=0.91$ for the order-2 field (measured $0.90$). The order-2 field is rougher than the order-0 field: in the metric, its unit cell at scale $\sigma$ has side $\sigma/\sqrt{c_x}=0.76\,\sigma$ against $1.41\,\sigma$, so that it has about $3.5$ times as many resolution elements per unit area in $d=2$.

\subsection{Threshold by the expected Euler characteristic}

\begin{theorem}[Euler characteristic threshold]\label{thm:ec}
Let $T$ be a centred Gaussian field of unit variance and class $C^2$ on $\M$, with positive definite induced metric. Then
\begin{equation}\label{eq:ec}
\P\Big(\sup_{\M}|T|\ge t\Big)=2\sum_{j=0}^{3}\L_j(\M)\,\rho_j(t)+o\big(e^{-(1+\eta)t^2/2}\big)\quad\text{for some }\eta>0,
\end{equation}
where the Euler characteristic densities are
\[
\rho_0(t)=1-\Phi(t),\quad \rho_1(t)=\frac{e^{-t^2/2}}{2\pi},\quad \rho_2(t)=\frac{t\,e^{-t^2/2}}{(2\pi)^{3/2}},\quad \rho_3(t)=\frac{(t^2-1)\,e^{-t^2/2}}{(2\pi)^2},
\]
and $\L_j(\M)$ are the Lipschitz--Killing curvatures (intrinsic volumes) of $\M$ in the induced metric. For $d=2$, writing $A(s)$ and $P(s)$ for the area and the perimeter of $W_s$, $\sigma=e^s$ and $\sigma_k=e^{s_k}$,
\begin{align}
\L_3&=c_x\sqrt{c_s}\Big[\int_{s_0}^{s_1}\frac{A(s)}{\sigma^2}\,\dd s-l_3\int_{s_0}^{s_1}\frac{P(s)}{\sigma}\,\dd s\Big],\label{eq:L3}\\
\L_2&=\frac12\Big[c_x\frac{A(s_0)-l_2P(s_0)\sigma_0}{\sigma_0^2}+c_x\frac{A(s_1)-l_2P(s_1)\sigma_1}{\sigma_1^2}+a_2\sqrt{c_xc_s}\int_{s_0}^{s_1}\frac{P(s)}{\sigma}\,\dd s\Big],\label{eq:L2}\\
\L_1&=\frac{\sqrt{c_x}}4\Big[\frac{P(s_0)}{\sigma_0}+\frac{P(s_1)}{\sigma_1}\Big]+\chi(W)\sqrt{c_s}\,(s_1-s_0)+\frac{c_x}{\pi\sqrt{c_s}}\Big[\frac{A(s_0)}{\sigma_0^2}-\frac{A(s_1)}{\sigma_1^2}\Big]-\frac{3}{2\pi c_s}\L_3,\label{eq:L1}
\end{align}
and $\L_0=\chi(W)$, the Euler characteristic of the window. The edge constants $(l_3,l_2,a_2)$ are given by \cref{prop:edgemetric}: $(0.551,0.323,1.000)$ for the order-0 field and $(0.496,0.332,1.231)$ for the order-2 field with $r=1/2$.
\end{theorem}

The threshold $t_\alpha$ solves $2\sum_j\L_j\rho_j(t_\alpha)=\alpha$, and the family-wise $p$-value of an observed maximum $t$ is $2\sum_j\L_j\rho_j(t)$, truncated at $1$.

\begin{proof}
For a Gaussian field of class $C^2$ with constant variance that is non-degenerate on a Whitney stratified manifold, the expected Euler characteristic of the excursion set $\{T\ge t\}$ equals $\sum_j\L_j\rho_j(t)$, where $\L_j$ are the intrinsic volumes of $\M$ in the induced metric (the Gaussian kinematic formula, \citealp[Chapters~12--13]{adler2007}). The difference from $\P(\sup T\ge t)$ is exponentially smaller \citep{taylor2005}. The factor $2$ covers both tails; the probability that both the maximum and the minimum exceed the threshold is of order $e^{-t^2}$ and is negligible. The intrinsic volumes are computed in \cref{prop:hyperbolic,prop:edgemetric}.
\end{proof}

The expected Euler characteristic heuristic was introduced for brain imaging by \citet{worsley1996}, and its scale-space version, which adds scale as a dimension of the search region, by \citet{siegmundworsley1995}. What is specific to our setting is that the fields are built from a point process rather than from a Gaussian random field, that the order-2 field has a new covariance structure, and that the window is arbitrary and the data near its edges are kept. These three features require the computations of the next propositions and the limit theorem of \cref{sec:fclt}.

\subsection{The geometry of the parameter space}

\begin{proposition}[The position--scale space is hyperbolic]\label{prop:hyperbolic}
Let $y=\sigma\sqrt{c_s/c_x}$. In the coordinates $(x,y)$, the metric \eqref{eq:metric} reads
\begin{equation}\label{eq:poincare}
\Omega=c_s\,\frac{|\dd x|^2+\dd y^2}{y^2},
\end{equation}
the metric of the Poincaré upper half-space with constant sectional curvature $-1/c_s$. For $d=2$ and a window $W$ that does not depend on $s$, in the interior and under CSR, $\L_3$ and $\L_2$ are given by \eqref{eq:L3}--\eqref{eq:L2} with $l_3=l_2=0$ and $a_2=1$, and $\L_1$ by \eqref{eq:L1}.
\end{proposition}

\begin{proof}
The change of variables is immediate: $\dd s=\dd\sigma/\sigma=\dd y/y$ and $c_x/\sigma^2=c_s/y^2$. For a three-dimensional Riemannian manifold with piecewise smooth boundary, $\L_1$ is the sum of three terms \citep[Chapter~10]{adler2007}: $(4\pi)^{-1}\int_\M\operatorname{Scal}\,\dd V$, where $\operatorname{Scal}$ is the scalar curvature; $(2\pi)^{-1}\int(k_1+k_2)\,\dd A$ over the faces of the boundary, where $k_1,k_2$ are the principal curvatures, positive for a convex boundary; and $(2\pi)^{-1}\int\theta\,\dd\ell$ over the edges, where $\theta$ is the exterior angle. In the Euclidean case this is Steiner's formula ($\L_1=3$ for the unit cube), and one checks that $\L_1=3\pi$ for the unit sphere $S^3$.
\begin{enumerate}[label=(\alph*),leftmargin=2em]
\item \emph{Scalar curvature.} $\operatorname{Scal}=6\times(-1/c_s)$, which gives the term $-3\L_3/(2\pi c_s)$.
\item \emph{Scale faces.} The faces $s=s_0$ and $s=s_1$ are horospheres $\{y=\text{const}\}$, whose two principal curvatures equal $1/\sqrt{c_s}$ in absolute value. The lower face bounds the horoball $\{y>y_0\}$, which is convex, and counts positively; the upper face bounds its complement and counts negatively. Their areas are $c_xA(s)/\sigma^2$. This gives the term $(c_x/(\pi\sqrt{c_s}))\{A(s_0)/\sigma_0^2-A(s_1)/\sigma_1^2\}$.
\item \emph{Lateral face.} The face $\partial W\times[s_0,s_1]$ is a vertical cylinder. For a conformal metric $g=e^{2\phi}g_E$, here with $\phi=\log(\sqrt{c_s}/y)$, a principal curvature becomes $e^{-\phi}(k_E+\partial\phi/\partial n)$, where $n$ is the Euclidean normal. The normal is horizontal, so $\partial\phi/\partial n=0$, and $k_1+k_2=(y/\sqrt{c_s})\,\kappa$, where $\kappa$ is the curvature of $\partial W$. The area element is $(c_s/y^2)\,\dd\ell\,\dd y$. The integral is $\sqrt{c_s}\int\kappa\,\dd\ell\int\dd y/y=2\pi\chi(W)\sqrt{c_s}(s_1-s_0)$ by the Gauss--Bonnet theorem; for a polygon the vertices play the role of $\kappa$.
\item \emph{Edges.} The edges $\partial W\times\{s_0\}$ and $\partial W\times\{s_1\}$ form a right angle, since a conformal transformation preserves angles: $\theta=\pi/2$, for a length $\sqrt{c_x}\,P(s)/\sigma$.
\end{enumerate}
\end{proof}

Since the curvature is $-1/c_s$, the parameter space is strongly curved for the order-0 field ($c_s=1$) and less so for the order-2 field ($c_s=6$). The two curvature terms in \eqref{eq:L1} are the ones that a Euclidean treatment of the parameter space would miss. Their effect on the expected Euler characteristic at low thresholds is large: at $t=1$ the formula with curvature terms predicts $162.3$ for the order-0 field, against $123.5$ without them, and $162.7\pm1.3$ is observed on simulated Gaussian fields (\cref{tab:ec_curv}). At the thresholds used in practice ($t\approx4$ to $5$), $\L_3\rho_3$ dominates and the curvature terms move the threshold by less than $0.01$.

\subsection{Exact metric near the edges of the window}

Near the boundary of $W$, the Campbell integrals of \cref{prop:edge} lose the part of the kernel that falls outside the window. The fields remain standardised, but their induced metric changes, and so do the intrinsic volumes.

\begin{proposition}[Exact metric near an edge]\label{prop:edgemetric}
Under CSR, near a straight edge of $W$, the induced metric of the standardised Gaussian limit depends on $\delta/\sigma$ only, where $\delta$ is the distance to the edge. Write $\Omega(\delta/\sigma)$ for this metric and $\Omega(\infty)$ for its interior value \eqref{eq:metric}. Then, up to terms of order $\sigma^2$ at the vertices of $W$, $\L_3$ is given by \eqref{eq:L3} with
\begin{equation}\label{eq:l3}
l_3=\int_0^\infty\Big(1-\sqrt{\det\Omega(u)/\det\Omega(\infty)}\Big)\,\dd u,
\end{equation}
and similarly for the scale faces (constant $l_2$, computed with the spatial block of $\Omega$) and for the lateral face (constant $a_2$, ratio of the area elements at $\delta=0$). By quadrature of the Campbell integrals,
\[
(l_3,l_2,a_2)=\begin{cases}(0.551,\,0.323,\,1.000) & \text{for the order-0 field},\\ (0.496,\,0.332,\,1.231) & \text{for the order-2 field}.\end{cases}
\]
\end{proposition}

\begin{proof}
By \cref{prop:campbell}, the metric of a standardised field $T(v)=\sum_j\psi(v,x_j)-\E$ is $\Omega(v)=\int\nabla_v\psi\,\nabla_v\psi^{\top}\,\Lambda(u)\,\dd u$, since $\Cov(T,\partial T)=\tfrac12\partial\Var T=0$. Under CSR with a half-plane, invariance under translations along the edge and under changes of scale gives the dependence on $\delta/\sigma$ only. Then $\L_3=\int_\M\sqrt{\det\Omega}$, and Fubini's theorem with $\dd A=\dd\ell\,\dd\delta$ in the band along the edge gives \eqref{eq:l3}. The constants $l_2$ and $a_2$ follow in the same way from $\L_2=\tfrac12\int_{\partial\M}\sqrt{\det\Omega|_{\partial\M}}$.
\end{proof}

\begin{figure}[t]
\centering
\includegraphics[width=\textwidth]{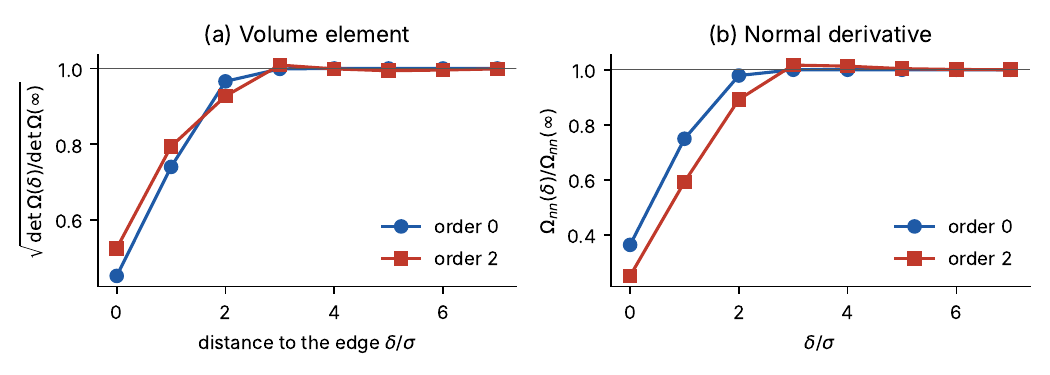}
\caption{\Cref{prop:edgemetric}. (a) Volume element $\sqrt{\det\Omega(\delta/\sigma)/\det\Omega(\infty)}$ of the induced metric as a function of the distance $\delta$ to a straight edge, in units of $\sigma$; its deficit integrates to $l_3$. (b) Variance of the derivative normal to the edge, relative to its interior value. Circles: order~0; squares: order~2.}
\label{fig:edgemetric}
\end{figure}

The quadrature recovers the interior metric to three decimals ($0.4999$ and $0.9993$ for the order-0 field; $1.7425$ and $5.9866$ for the order-2 field), which is an independent check of \cref{prop:metric}. \Cref{fig:edgemetric} shows the components of the metric as functions of the distance to the edge. Near the edge, the normal derivative loses up to $64\,\%$ (order~0) and $75\,\%$ (order~2) of its variance; the effect vanishes beyond $3\sigma$ (order~0) and $6\sigma$ (order~2). Ignoring this band overestimates $\L_3$ by about $l_3P\sigma/A$, that is by about $20\,\%$ for $500$ points in the unit square, and the threshold computed with the interior metric has a true level of $0.045$ to $0.047$ instead of $0.05$. The exact edge constants remove this conservatism (\cref{tab:ec_edge}).

The edge terms of $\L_1$ (dihedral angle, length of the edges and curvature of the metric within the band) are not computed. Several variants were tried (measured angle, its supplement, right angle); none fits both orders better than the right angle, which we keep. Their effect on the expected Euler characteristic is below $3\,\%$ at $t=1$ and negligible at the thresholds used in practice (\cref{sec:sim:ec}).

\subsection{Metric under an inhomogeneous null}

\begin{proposition}[Log-linear trend and the order-0 metric]\label{prop:trendmetric}
If $\Lambda(u)=\exp(a+b^{\top}u)$ near $x$, the induced metric of the standardised order-0 field at scale $\sigma$ is
\[
\Omega_{xx}=\frac{I}{2\sigma^2},\qquad \Omega_{xs}=\frac b2,\qquad \Omega_{ss}=\frac d2+\frac{\sigma^2|b|^2}2,
\]
and its determinant is unchanged: $\det\Omega=(2\sigma^2)^{-d}\,d/2$. The volume $\L_3$ is therefore the same as under CSR; only the shape of the metric changes, at second order in $\sigma|b|$.
\end{proposition}

\begin{proof}
Under the density proportional to $w^2\Lambda$, $u-x$ is Gaussian with mean $m=\sigma^2b/2$ and covariance $\sigma^2I/2$. The derivatives of the standardised field are the centred versions of $(u-x)/\sigma^2$ and $|u-x|^2/\sigma^2$. Their variances and covariance are those of a non-central Gaussian: $1/(2\sigma^2)$ per coordinate, $d/2+2|m|^2/\sigma^2=d/2+\sigma^2|b|^2/2$, and $m/\sigma^2=b/2$. The Schur complement gives $\det\Omega=(2\sigma^2)^{-d}(d/2+\sigma^2|b|^2/2-\sigma^2|b|^2/2)$.
\end{proof}

\Cref{prop:trendmetric} justifies the use of the CSR intrinsic volumes under a smooth estimated trend, which is what the software does. For a general intensity the metric can be computed by the same Campbell integrals as in \cref{prop:edgemetric}; we have not found this necessary for the trends considered in \cref{sec:simulations,sec:applications}.

\subsection{From Poisson patterns to Gaussian fields}\label{sec:fclt}

\Cref{thm:ec} concerns Gaussian fields, while $T_0$ and $T_2$ are functionals of a Poisson process. The following theorem connects the two.

\begin{theorem}[Functional limit with rate]\label{thm:fclt}
Assume:
\begin{enumerate}[label=(H\arabic*),leftmargin=2.8em]
\item $\Lambda=\rho\lambda$, where $\lambda$ is continuous on the compact window $W$, bounded below by $\lambda_{\min}>0$ on $W$ and zero outside $W$;
\item the kernel is Gaussian and untruncated;
\item $\sigma$, $r$ and the compact set $\M$ are fixed, and $\rho\to\infty$, so that $N=\inf_{\M}N_\sigma(x)\to\infty$.
\end{enumerate}
Let $T$ be either $T_0$ or $T_2$, centred and standardised by \cref{prop:edge}, and let $G$ be the centred Gaussian field with the same limiting covariance. Then:
\begin{enumerate}[label=(\roman*),leftmargin=2em]
\item $T$ converges in distribution to $G$ in the space $C(\M)$ of continuous functions with the uniform norm, and $G$ is almost surely of class $C^\infty$;
\item there is a constant $C$ depending only on $\M$, $\lambda$, $\sigma$ and $r$ such that
\[
\sup_t\Big|\P\Big(\sup_\M|T|\le t\Big)-\P\Big(\sup_\M|G|\le t\Big)\Big|\le C\,(\log N)^{7/6}N^{-1/6};
\]
\item for the threshold $t_\alpha$ of \cref{thm:ec} computed with the intrinsic volumes of $G$,
\[
\Big|\P\Big(\sup_\M|T|\ge t_\alpha\Big)-\alpha\Big|\le C(\log N)^{7/6}N^{-1/6}+C'e^{-(1+\eta)t_\alpha^2/2}\quad\text{for some }\eta>0.
\]
\end{enumerate}
\end{theorem}

\begin{proof}
\emph{Step 1: a sum of independent fields.} Let $n=\lceil\rho\rceil$. By the superposition property, $X$ has the distribution of $X_1\cup\dots\cup X_n$, where the $X_i$ are independent Poisson processes with intensity $(\rho/n)\lambda$. The local sums are additive, $S=\sum_iS_i$. Hence $T_0=n^{-1/2}\sum_i\xi_i$, where $\xi_i(v)=\sqrt n\{B_i(v)-\E B_i(v)\}/(\rho\int w^2\lambda)^{1/2}$ are independent and identically distributed centred fields of unit variance. Since $0\le w\le1$, $|\xi_i(v)|\le c\{|X_i(W)|+\E|X_i(W)|\}$, where $|X_i(W)|$ is Poisson with mean at most $\int\lambda$: $\sup|\xi_i|$ is sub-exponential uniformly in $\rho$. The same holds for the eight components of $S$.

\emph{Step 2: functional convergence.} Each $\xi_i$ is of class $C^1$ in $v=(x,s)$, with a Lipschitz constant $M_i\le c\{|X_i(W\oplus\tau\sigma_{\max})|+1\}$ that is square integrable. The central limit theorem in $C(\M)$ of \citet{jainmarcus1975} applies, because $\M$ is a compact subset of $\R^{d+1}$ and the entropy integral is finite: $n^{-1/2}\sum_i\xi_i$ converges to $G$. For $T_2$, $S$ converges in the same way in $C(\M)^8$. On $\M$, $\mu=\E S$ stays at a positive distance from the singularities of $g$: $\E B\ge\lambda_{\min}\int_Ww$ and $\E V>0$, two continuous functions on a compact set. The map $S\mapsto g(S)$, a composition with a smooth function, is therefore Hadamard differentiable from $C(\M)^8$ to $C(\M)$ at $\mu$, and the functional delta method \citep[Theorem~20.8]{vandervaart1998} gives the limit $\nabla g(\mu)^{\top}G_S$. The bias $\beta/s_Z$ is deterministic and of order $N^{-1/2}$. The limiting covariance is $C^\infty$ because the kernel is Gaussian, so that $G$ is almost surely $C^\infty$.

\emph{Step 3: rate.} Take a net of $\M$ with mesh $N^{-1}$ in units of $\sigma$, of cardinality $p\le CN^{d+1}$. On this net, the maximum of $n^{-1/2}\sum_i\xi_i$ is the maximum of $p$ coordinates of a sum of independent sub-exponential vectors. The high-dimensional central limit theorem over hyperrectangles of \citet{cck2017} bounds the Kolmogorov distance to the Gaussian maximum by $C\{\log^7(pn)/n\}^{1/6}=C(\log N)^{7/6}N^{-1/6}$; for $|T|$ the coordinates are doubled. Between net points, $|T(v)-T(v')|\le|v-v'|\sum_j|\nabla\psi(x_j)|$, which is at most $CN^{-1}\{|X(W\oplus\tau\sigma_{\max})|+N\}/\sqrt N=O(N^{-1/2})$ with probability at least $1-e^{-cN}$, and similarly for $G$. The anti-concentration inequality for the maximum of a Gaussian vector with unit variances \citep{cck2015} turns this discrepancy into an error $O(N^{-1/2}(\log N)^{1/2})$. For $T_2$ there remains the linearisation remainder: on the event where $\sup|\delta S_k|/|\mu_k|\le c(\log N/N)^{1/2}$, which has probability at least $1-1/N$ by Bernstein's inequality on the net followed by the Lipschitz bound, the uniform distance between $T_2$ and its linear part is at most $C\log N/\sqrt N$, which costs $O((\log N)^{3/2}N^{-1/2})$. All these terms are dominated by $(\log N)^{7/6}N^{-1/6}$.

\emph{Step 4: threshold.} $G$ is of class $C^2$, has unit variance and a positive definite metric on $\M$ (\cref{prop:metric,prop:edgemetric}); \cref{thm:ec} applies to $G$, and (iii) follows from (ii).
\end{proof}

\begin{remark}
(a) The rate $N^{-1/6}$ is the generic rate for maxima of independent sums. It is not sharp in the present setting, and the corrections of \cref{sec:finite} perform much better in practice: \cref{thm:fclt} guarantees that the test is asymptotically exact, and the corrections deal with finite samples. (b) The truncation at $\tau=3$ makes the field discontinuous. It removes a fraction $e^{-\tau^2}\approx1.2\times10^{-4}$ of the variance of the order-0 field and about $0.4\,\%$ of that of the order-2 field; the theorem concerns the untruncated kernel, from which the truncated field differs only to this accuracy. (c) The argument also covers the projected field of the inhomogeneous null hypothesis (\cref{prop:projection}): $\hat\theta-\theta=I^{-1}U+O_P(1/N)$, where $U$ is again a sum of independent fields.
\end{remark}

%% file: sections/s5_finite.tex
\section{Finite-sample corrections}\label{sec:finite}

The limit theorems of \cref{sec:sampling,sec:simultaneous} are first-order statements. At the smallest scales of the range, the expected effective number of points is about $40$, and two effects of order $N^{-1/2}$ are visible: the skewness of the fields, which makes the upper tail heavier than the Gaussian tail, and the discreteness of the grid on which the maximum is computed. This section corrects both analytically.

\subsection{Skewness: Cornish--Fisher transformation}

Both fields have a skewness $\gamma$ of order $N_\sigma^{-1/2}$. We replace $T$ by
\begin{equation}\label{eq:cf}
T^*=T-\frac{\gamma}{6}(T^2-1),
\end{equation}
continued linearly beyond $|T|=1.5/\gamma$ so that the transformation remains monotone. For the order-0 field, $\gamma=\gamma_0$ is exact (\cref{prop:order0}). For the order-2 field, the finite-sample variance and skewness are given by the following proposition, without simulation.

\begin{proposition}[Finite-sample variance and skewness of the order-2 field]\label{prop:finite}
Let $\mu$ and $\Gamma$ be as in \cref{prop:edge}, let $K(i,j,k)=\int f_if_jf_k\Lambda$ be the third-order cumulants of $S$ (\cref{prop:campbell}), and let $g_i$, $H_{jk}$ and $D_{jkl}$ be the first, second and third derivatives of $Z=g(S)$ at $\mu$, with summation over repeated indices. Then
\begin{align*}
\Var Z&=g^{\top}\Gamma g+g_iH_{jk}K(i,j,k)+\tfrac12\tr(H\Gamma H\Gamma)+g_iD_{jkl}\Gamma_{ij}\Gamma_{kl}+O(N^{-3}),\\
\kappa_3(Z)&=g_ig_jg_kK(i,j,k)+3g_ig_jH_{kl}\Gamma_{ik}\Gamma_{jl}+O(N^{-3}).
\end{align*}
Under CSR in the interior, for $d=2$, $r=1/2$ and $\tau=3$, this gives $\Var T_2=1+a/N_S$ and a skewness $b/\sqrt{N_S}$ with
\[
a=1.525,\qquad b=0.807
\]
(without truncation, $a=1.412$ and $b=0.660$).
\end{proposition}

\begin{proof}
Expand $g$ to third order around $\mu$ and take expectations of products of the deviations $\delta S$ by \cref{prop:campbell}: $\E\,\delta S_i\delta S_j=\Gamma_{ij}$, $\E\,\delta S_i\delta S_j\delta S_k=K(i,j,k)$, and the fourth moment equals $\Gamma_{ij}\Gamma_{kl}+\Gamma_{ik}\Gamma_{jl}+\Gamma_{il}\Gamma_{jk}+O(N^{-3})$, since the fourth cumulant is $O(N^{-3})$. The terms of order $N^{-2}$ are retained \citep[Chapter~3]{mccullagh1987}. The three terms of $a$ are $-1.561$, $+1.488$ and $+1.598$.
\end{proof}

\begin{figure}[t]
\centering
\includegraphics[width=0.92\textwidth]{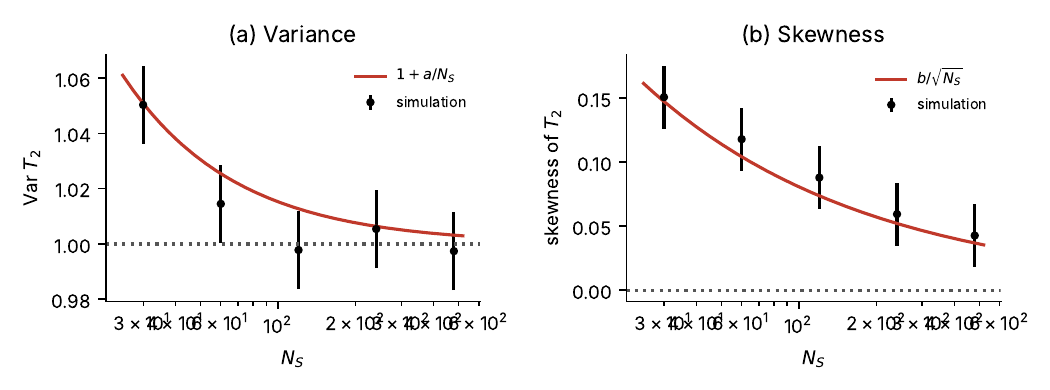}
\caption{\Cref{prop:finite}. Variance (left) and skewness (right) of $T_2$ under CSR at an interior point as functions of the expected effective number of points $N_S$. Points: Monte Carlo estimates with $40\,000$ draws each and $\pm2$ standard errors. Lines: the analytic values $1+a/N_S$ and $b/\sqrt{N_S}$ with $a=1.525$ and $b=0.807$ (solid), and the first-order values $1$ and $0$ (dotted).}
\label{fig:finite}
\end{figure}

A control simulation with $40\,000$ draws for each value of $N_S$ between $30$ and $480$ gives $\hat a=1.30\pm0.18$ and $\hat b=0.86\pm0.06$, compatible with the analytic values (\cref{fig:finite}). It also confirms the centring $\beta$: the mean of $T_2$ is below $0.005$ in absolute value. The same formulae apply at every point, near the boundary and under an inhomogeneous null, with the Campbell integrals of \cref{prop:edge}; the current software uses the interior constants.

The Cornish--Fisher transformation is justified pointwise by moderate deviations. For the maximum, the situation is more subtle, and the following proposition states what is and what is not covered.

\begin{proposition}[Cornish--Fisher for a point and for the maximum]\label{prop:cornish}
\begin{enumerate}[label=(\alph*),leftmargin=2em]
\item The order-0 field is a sum of independent fields with exponential moments (Step~1 of the proof of \cref{thm:fclt}). Cramér's moderate deviation theorem \citep[Chapter~VIII]{petrov1975} gives, uniformly in $0\le t=o(N^{1/2})$,
\[
\P(T_0>t)=\{1-\Phi(t)\}\exp\Big\{\frac{\gamma_0t^3}6+O\Big(\frac{t^4}N\Big)\Big\}\Big\{1+O\Big(\frac{1+t}{\sqrt N}\Big)\Big\},
\]
and the transformation \eqref{eq:cf} removes the term $\gamma_0t^3/6$: $\P(T_0^*>t)=\{1-\Phi(t)\}\{1+O(t^4/N+(1+t)/\sqrt N)\}$. The same statement holds for the order-2 field after linearisation, with the skewness of \cref{prop:finite}.
\item For the maximum, the first-order Edgeworth expansion of the Euler characteristic densities involves three skewness parameters built on $\kappa(T,T,T)$, $\kappa(T,T,\partial^2T)$ and $\kappa(\partial T,\partial T,\partial^2T)$ \citep{matsubara2003}. For the order-0 field under CSR in the interior, the model $T=h(G)$ with $h(g)=g+\gamma_0(g^2-1)/6$, which underlies the Cornish--Fisher correction, reproduces the first two exactly: $\kappa(T,\partial_iT,\partial_iT)=\tfrac23\gamma_0\Omega_{ii}$ and $\kappa(T,T,\partial_{ii}T)=-\tfrac43\gamma_0\Omega_{ii}$. It also reproduces $\kappa(\partial_iT,\partial_iT,\partial_{ii}T)=0$, but not $\kappa(\partial_iT,\partial_iT,\partial_{jj}T)$ for $i\ne j$, for which it gives $-\tfrac23\gamma_0\Omega_{ii}\Omega_{jj}$ instead of $-\tfrac89\gamma_0\Omega_{ii}\Omega_{jj}$.
\end{enumerate}
\end{proposition}

\begin{proof}
(a) is Cramér's theorem applied to the sum of Step~1, whose Cramér series starts with $\gamma_0/6$. (b) By \cref{prop:campbell}, each mixed cumulant is an integral of $w^3$ times a polynomial in $u$, computed under the Gaussian density proportional to $w^3$, which has variance $\sigma^2/3$ per coordinate. For example, $\int w(\partial_1w)^2=\int w^3u_1^2/\sigma^4=(3\sigma^2)^{-1}\int w^3$, hence $\tfrac23\gamma_0\Omega_{11}$ with $\Omega_{11}=1/(2\sigma^2)$. On the side of the model, expand $h(G)$ to first order in $\gamma_0$ and use the independence of $G$, $\partial_iG$ and $\partial_{ii}G+\Omega_{ii}G$.
\end{proof}

In the expansion of $\rho_j$, the three parameters multiply Hermite polynomials of degrees $j+2$, $j$ and $j-2$ \citep{matsubara2003}. The only term that is not reproduced is the one of lowest degree; its relative effect on $\rho_3$ is of order $\gamma_0/t$, that is of the order of $5\,\%$ of the $p$-value for $N\approx40$ and $t\approx4$, up to a constant that we have not computed. This is the only second-order approximation that remains in the threshold of the order-0 field. For the order-2 field, the mixed cumulants have not yet been computed.

\subsection{Grid: parabolic refinement of the maximum}

\Cref{thm:ec} concerns the maximum of the continuous field. In practice the field is computed on a grid with step $0.5\,\sigma$ in space and $\log2/4$ in log-scale. For the order-2 field, which is rougher ($c_x=1.74$), the grid maximum underestimates the continuous maximum markedly, and the test becomes conservative.

\begin{lemma}[Parabolic vertex]\label{lem:parabola}
Let $f(v)=f^*-\tfrac12(v-v^*)^{\top}H(v-v^*)$ be a quadratic function with $H$ positive definite and diagonal in the axes of the grid, and let $v_0$ be a grid point with neighbours $v_0\pm\delta_ke_k$ along each axis $k$, with values $a_k$, $b=f(v_0)$ and $c_k$. Then
\[
f^*=b+\sum_k\frac{(a_k-c_k)^2}{8(2b-a_k-c_k)}.
\]
\end{lemma}

\begin{proof}
Along axis $k$, $f$ is a parabola whose vertex, determined by the three values, exceeds $b$ by $(a_k-c_k)^2/\{8(2b-a_k-c_k)\}$. Since $H$ is diagonal, the gains along the axes add up.
\end{proof}

For a stationary Gaussian field of unit variance, $\E[\nabla^2T\mid T=t]=-t\Var(\nabla T)$ \citep{adler2007}, which is diagonal in our coordinates (\cref{prop:metric}): the cross terms vanish on average near a high maximum. In practice we apply \cref{lem:parabola} around the $20$ largest grid maxima of $|T|$, with the gain along each axis bounded so that the vertex stays between the three points, and retain the largest refined maximum. The cost is negligible.

\begin{proposition}[Error of the parabolic refinement]\label{prop:grid}
Let $T$ be of class $C^3$ near a local maximum $v^*$ with value $t$, and let $v_0$ be the nearest grid point, with steps $\delta_k$; write $\varepsilon_k=\delta_k\sqrt{\Omega_{kk}}$ for the steps measured in the metric.
\begin{enumerate}[label=(\alph*),leftmargin=2em]
\item Without refinement, the grid maximum underestimates $t$ by at most $\tfrac t8\sum_k\varepsilon_k^2\{1+o(1)\}$ as $t\to\infty$, and on average over a uniform position of the vertex in the cell, by $\tfrac t{24}\sum_k\varepsilon_k^2$.
\item After \cref{lem:parabola}, the error is at most $\tfrac14\sum_{k<l}|H_{kl}|\delta_k\delta_l+O(\|\nabla^3T\|\delta^3)$, where $H_{kl}$ are the off-diagonal terms of the Hessian.
\item For a Gaussian field of unit variance, conditionally on $T(v^*)=t$ and $\nabla T(v^*)=0$, the Hessian equals $-t\Omega+R$, where $R$ is a centred Gaussian matrix whose distribution does not depend on $t$ \citep[Chapter~6]{adler2007}. The off-diagonal terms are therefore of order one in probability, while the diagonal terms are of order $t$: the error of the refined grid does not grow with $t$, whereas that of the raw grid grows linearly in $t$.
\end{enumerate}
\end{proposition}

\begin{proof}
(a) Taylor expansion to second order with Hessian $-t\Omega\{1+o(1)\}$ and a distance at most $\delta_k/2$ along each axis. (b) Along each axis, the parabola through the three values is exact up to $O(\delta^3)$; summing the gains axis by axis ignores the cross terms $H_{kl}(v^*_k-v_{0,k})(v^*_l-v_{0,l})$, bounded by $|H_{kl}|\delta_k\delta_l/4$. (c) is the Gaussian regression of the Hessian on $(T,\nabla T)$, with $\Cov(\nabla^2T,T)=-\Omega$ and $\Cov(\nabla^2T,\nabla T)=0$ for a field of constant variance.
\end{proof}

For the order-2 field with our steps ($\varepsilon_x=0.66$ and $\varepsilon_s=0.42$), the mean underestimation without refinement is about $0.20$ at $t=4.5$, and $0.59$ at worst; for the order-0 field ($\varepsilon_x=0.35$ and $\varepsilon_s=0.17$), it is about $0.05$. This explains why the order-2 test on the raw grid has a rejection rate of $0.8$ to $2.3\,\%$ at level $5\,\%$ and recovers its level after refinement, whereas the order-0 test depends little on it. We check the refinement in two independent ways in \cref{sec:sim:grid}: against a grid twice as fine, and against the $p$-value of discrete local maxima of \citet{worsley2005}.

%% file: sections/s6_software.tex
\section{Algorithm and software}\label{sec:software}

\subsection{Algorithm}

The whole procedure requires one pass over the data and a small number of convolutions, and no simulation. Its steps are the following.

\begin{enumerate}[label=\textbf{Step \arabic*.},leftmargin=4.2em]
\item \emph{Range of scales.} $\sigma_{\min}$ is such that $\hat\rho(4\pi\sigma_{\min}^2)=40$, $\sigma_{\max}$ is one tenth of the smallest side of the bounding box of $W$, and the scales are spaced by $\log2/4$ in log-scale; $r=1/2$ and $\tau=3$.
\item \emph{Null intensity.} Under CSR, $\hat\rho=n/|W|$. Under the inhomogeneous null, $\hat\theta$ maximises the Poisson log-likelihood $\sum_j\theta^{\top}z(x_j)-\int_W e^{\theta^{\top}z}$, computed by quadrature on a grid and maximised by a trust-region Newton method. This gives $\hat\Lambda=\lambda_{\hat\theta}\mathbf 1_W$ on a grid of mesh $h=\sigma_{\min}/4$.
\item \emph{Reference maps.} For each scale, fast Fourier correlations of $\hat\Lambda$ with the kernels of the form polynomial $\times$ Gaussian of \cref{prop:edge} give $m_0$, $v_0$, $\gamma_0$ and $b$ (\cref{prop:projection}) for the order-0 field, and $Z_0$, $\beta$, $s_Z$ and $N_S$ for the order-2 field.
\item \emph{Observed fields.} At each node of a grid of step $0.5\,\sigma$ in $W$ where $N_S\ge30$, the sums $B$, $D$, $A$ at the two scales are computed with a $k$-d tree (radius $\tau\sigma/r$). This gives $T_0$ and $T_2$, corrected by \eqref{eq:cf}.
\item \emph{Thresholds.} The area and perimeter of the tested region at each scale give the intrinsic volumes of \cref{thm:ec}, including the curvature terms and the edge constants, with $(c_x,c_s)=(1/2,1)$ for the order-0 field and $(1.743,5.995)$ for the order-2 field; then $t_\alpha$ and the family-wise $p$-values.
\item \emph{Refined maximum.} \Cref{lem:parabola} is applied around the $20$ largest grid maxima of $|T|$.
\item \emph{Combined test.} The null hypothesis is rejected if either order exceeds its threshold at level $\alpha/2$ (Bonferroni); the combined $p$-value is $\min\{1,2\min(p_0,p_2)\}$.
\item \emph{Maps.} At each scale, the regions where $T_0$ exceeds $+t_\alpha$ (excess) or falls below $-t_\alpha$ (deficit), and those where $T_2$ exceeds $+t_\alpha$ (concentration) or falls below $-t_\alpha$ (hollow, \cref{prop:sign}). These regions are controlled at level $\alpha$ jointly over all positions and scales.
\end{enumerate}

\paragraph{Computational cost.} Steps 3 and 5 cost $O(G\log G)$ per scale, where $G$ is the number of grid cells; Step 4 costs $O(nk)$, where $k$ is the mean number of neighbours within the search radius. On a single processor core, a complete analysis under CSR (both orders, exact edges, window geometry) takes less than one second for $514$ points on two scales, and $16$ seconds for $8\,488$ points on eleven scales in a real non-convex polygon. For comparison, the global $L$-function test with $99$ simulations says neither where nor at which scale, and Kulldorff's scan statistic requires $49$ to $99$ simulated patterns per analysis.

\subsection{The \pkg{sdgd} package}

The procedure is implemented in the open-source Python package \pkg{sdgd} \citep{sdgdsoftware}, released under the MIT licence.

\begin{itemize}[leftmargin=2em]
\item Source code, tests and reproduction scripts: \url{https://github.com/OBRIEN1000/sdgd}
\item Python Package Index: \url{https://pypi.org/project/sdgd/}
\end{itemize}

\paragraph{Installation.} The package requires Python $\ge3.10$, NumPy, SciPy and Shapely $\ge2.0$. It is installed from the Python Package Index with
\begin{lstlisting}[language=bash]
pip install sdgd
\end{lstlisting}
or, for the development version, with
\begin{lstlisting}[language=bash]
pip install git+https://github.com/OBRIEN1000/sdgd.git
\end{lstlisting}

\paragraph{Interface.} The public functions are listed in \cref{tab:api} and the attributes of the result object in \cref{tab:result}. The window may be a Shapely polygon, possibly with holes and several components, a bounding box $(x_{\min},y_{\min},x_{\max},y_{\max})$, or an $(m,2)$ array of vertices; if it is omitted, the bounding box of the points is used. Additional covariates of the null intensity are passed as functions $f(x,y)$ through the argument \texttt{covariates}.

\begin{table}[t]
\centering
\caption{Public functions of the \pkg{sdgd} package (version 0.1.0).}
\label{tab:api}
\small
\begin{tabularx}{\textwidth}{@{}>{\raggedright\arraybackslash}p{5.3cm}X@{}}
\toprule
Function & Purpose \\
\midrule
\texttt{sdgd\_test(points, window=None, null="csr", degree=2, covariates=None, sigmas=None, alpha=0.05, r=0.5, tau=3.0, refine=True)} & Complete multi-scale test of \cref{sec:software}: fields $T_0$ and $T_2$ on all scales, exact intrinsic volumes, simultaneous thresholds and family-wise $p$-values. \texttt{null} is \texttt{"csr"} or \texttt{"inhom"}; \texttt{degree} is the degree of the log-polynomial trend; \texttt{sigmas} overrides the default range of scales. Returns an \texttt{SDGDResult}. Also available as \texttt{sdgd.test}.\\
\texttt{simulate\_poisson(window, intensity, rng=None)} & Simulates a homogeneous Poisson pattern in a window, for checks and power studies.\\
\texttt{scale\_range(window, intensity, r=0.5, n\_min=40, frac=10)} & Default range of scales of \cref{sec:setting}: $N_{\sigma_{\min}}=40$, $\sigma_{\max}$ one tenth of the smallest side of the bounding box.\\
\texttt{metric\_constants(order)} & Constants $(c_x,c_s)$ of \cref{prop:metric} for order $0$ or $2$.\\
\bottomrule
\end{tabularx}
\end{table}

\begin{table}[t]
\centering
\caption{Attributes and methods of the \texttt{SDGDResult} object returned by \texttt{sdgd\_test}.}
\label{tab:result}
\small
\begin{tabularx}{\textwidth}{@{}>{\raggedright\arraybackslash}p{4.0cm}X@{}}
\toprule
Attribute or method & Content \\
\midrule
\texttt{p\_value} & Family-wise $p$-values: dictionary with keys \texttt{order0}, \texttt{order2} and \texttt{combined}.\\
\texttt{max\_stat}, \texttt{threshold} & Refined maximum of $|T|$ over positions and scales, and simultaneous threshold $t_\alpha$, for each order.\\
\texttt{lkc} & Intrinsic volumes $\L_0,\dots,\L_3$ of the parameter space for each order.\\
\texttt{sigmas}, \texttt{fields} & Scales tested; for each scale, the evaluation grid and the values of $T_0$ and $T_2$.\\
\texttt{theta}, \texttt{null}, \texttt{n\_points}, \texttt{window}, \texttt{alpha} & Fitted parameters of the null intensity and settings of the analysis.\\
\texttt{exceedances(order, alpha)} & Grid points and scales where $|T|$ exceeds the simultaneous threshold, with the sign of the departure.\\
\texttt{summary()} & Text summary of the analysis.\\
\bottomrule
\end{tabularx}
\end{table}

\paragraph{Example.} The following code simulates a homogeneous pattern with one small cluster, tests it under CSR and under an inhomogeneous null with a quadratic trend, and extracts the locations and scales of the significant departures.
\begin{lstlisting}[language=Python]
import numpy as np
import sdgd

rng = np.random.default_rng(1)
background = sdgd.simulate_poisson((0, 0, 1, 1), 1500, rng=rng)
cluster = np.clip(rng.normal([0.3, 0.7], 0.02, size=(120, 2)), 0, 1)
points = np.vstack([background, cluster])

res = sdgd.sdgd_test(points, window=(0, 0, 1, 1))   # null: CSR
print(res.summary())
print(res.p_value)              # {'order0': ..., 'order2': ..., 'combined': ...}
hits = res.exceedances(order=0) # where and at which scale, at level 5%

# inhomogeneous Poisson null, log-quadratic trend in the coordinates
res_inh = sdgd.sdgd_test(points, window=(0, 0, 1, 1),
                         null="inhom", degree=2)
\end{lstlisting}

\paragraph{Quality assurance.} The package contains a test suite (\texttt{pytest}) with seven tests: the version and the metric constants of \cref{prop:metric}; the Euler characteristic densities and the threshold of \cref{thm:ec}; a run on a CSR pattern that must not be significant; the detection of a strong planted cluster; the absorption of a smooth trend by the inhomogeneous null; and the validation of inputs. The suite runs by continuous integration on Python 3.10 to 3.13 at every commit, and releases are published on the Python Package Index from tagged versions of the repository.

\paragraph{Reproducibility.} The directory \texttt{reproduce/} of the repository contains every script and every result file behind the tables and figures of this paper, with fixed random seeds; \cref{app:repro} gives the correspondence between tables, figures and scripts. The real data sets come from the R package \pkg{spatstat.data} \citep{spatstatdata}, version 3.1-9, and are read in Python with the package \pkg{rdata}, without R. They are not redistributed; the scripts take the path of the downloaded data directory as an argument.

%% file: sections/s7_simulations.tex
\section{Simulation study}\label{sec:simulations}

\subsection{Design}\label{sec:sim:design}

Unless stated otherwise, the window is the unit square and patterns contain about $3\,000$ points. We follow two rules, which were already those of the first paper: competing methods are used with their standard settings, and unfavourable results are reported. The nominal level is always $5\,\%$. For a proportion of $5\,\%$ estimated on $m$ patterns, the $95\,\%$ confidence interval is $\pm2.5$ percentage points for $m=300$ and $\pm1.6$ for $m=700$.

\paragraph{Null models.}
\begin{itemize}[leftmargin=2em]
\item \emph{CSR}: homogeneous Poisson process with intensity $3\,000$.
\item \emph{Trend}: inhomogeneous Poisson process with $\log\lambda(x,y)=\text{const}+1.4\,x-4(y-1/2)^2$, a ratio of about $4$ between the extreme intensities, and $3\,000$ points on average. The fitted model is a polynomial of degree $2$ in the coordinates.
\end{itemize}

\paragraph{Alternatives.}
\begin{itemize}[leftmargin=2em]
\item \emph{Clusters}: on the background (CSR or trend), $k$ Gaussian clusters with standard deviation $s$ are added, each with a Poisson number of points of mean $m$, centred uniformly in $[0.15,0.85]^2$: $(k,m,s)=(3,20,0.015)$, small dense clusters; $(3,50,0.05)$, medium clusters; $(12,10,0.02)$, weak clusters.
\item \emph{Shapes with an unchanged number of points}: on a CSR pattern, inside $k$ discs of radius $R$ placed at random, the points are moved without adding or removing any: onto a diameter of random orientation (filaments), onto the circle of radius $R$ (rings), towards the centre by a factor $2$ (compressions), or onto a regular spiral (local regularity).
\end{itemize}

\paragraph{Competing methods.}
\begin{itemize}[leftmargin=2em]
\item Global $L$-function: maximal deviation from $L(t)=t$ over $8$ to $12$ distances, border correction, envelope from $19$ to $99$ simulated CSR patterns \citep{ripley1977,baddeley2015}.
\item Quadrat counts: $8\times8$ quadrats, $\chi^2$ test.
\item Inhomogeneous $K$-function \citep{baddeley2015}: border correction, simulations of the fitted model, with or without refitting the intensity on each simulated pattern.
\item Inhomogeneous quadrat counts: expected counts under the fitted model.
\item Kulldorff's circular scan statistic \citep{kulldorff1997}: Poisson model conditional on the total count, $576$ centres and $10$ radii from $0.02$ to $0.20$, excesses and deficits, $99$ simulations under CSR or $49$ simulations of the refitted model.
\end{itemize}

\subsection{Pointwise sampling law}\label{sec:sim:pointwise}

We compare $T_2$ with the standard normal distribution at an interior point, on $50\,000$ CSR patterns per row ($12\,500$ in dimension $3$), with $\sigma_S=0.03$ and $r=1/3$ in $d=2$ ($\sigma_S=0.04$ in $d=3$). Three treatments of the evaluation point are compared: a fixed point that does not belong to the pattern; a point of the pattern removed from its own neighbourhood (leave-one-out); and a point of the pattern kept in its neighbourhood, as in the first paper.

\begin{table}[t]
\centering
\caption{Pointwise null distribution of $T_2$ at an interior point under CSR ($r=1/3$). Rejection at nominal level $5\,\%$ (two-sided); $95\,\%$ confidence half-width $0.002$ in $d=2$ and $0.004$ in $d=3$.}
\label{tab:pointwise}
\begin{tabular}{rrrlrrr}
\toprule
$d$ & $\rho$ & $N_S$ & Evaluation point & Mean of $T_2$ & Std.\ dev. & Rejection \\
\midrule
2 & 3\,162 & 35.8 & fixed & $+0.000$ & 1.014 & 0.054\\
2 & 3\,162 & 35.8 & removed & $+0.006$ & 1.018 & 0.055\\
2 & 3\,162 & 35.8 & kept & $+0.425$ & 0.990 & 0.069\\
2 & 7\,943 & 89.8 & fixed & $+0.006$ & 1.009 & 0.052\\
2 & 7\,943 & 89.8 & kept & $+0.267$ & 0.992 & 0.057\\
2 & 1\,000 & 11.3 & fixed & $+0.016$ & 1.068 & 0.066\\
2 & 1\,000 & 11.3 & kept & $+0.730$ & 0.977 & 0.106\\
3 & 20\,000 & 57.0 & fixed & $+0.008$ & 1.008 & 0.054\\
3 & 20\,000 & 57.0 & kept & $+0.588$ & 0.964 & 0.084\\
\bottomrule
\end{tabular}
\end{table}

\Cref{tab:pointwise} confirms \cref{thm:clt} as soon as $N_S$ exceeds about thirty: zero mean, standard deviation close to one and rejection between $5.2$ and $5.5\,\%$. Keeping the evaluation point shifts the mean by $0.425$ standard deviations at $\rho=3\,162$, as predicted by \cref{cor:palm} ($0.42$ to $0.43$), and produces the rejection rate $0.069$ of the first paper. The predicted shifts in the other rows are $0.27$ ($\rho=7\,943$), $0.76$ ($\rho=1\,000$) and $0.56$ ($d=3$), against $0.267$, $0.730$ and $0.588$ observed. At low intensity ($\rho=1\,000$, $N_S=11$), the standard deviation rises to $1.068$ and the rejection rate to $6.6\,\%$: this is the heavier tail at moderate $N$ that the corrections of \cref{sec:finite} address. In the multi-scale procedure, the smallest scale is chosen so that $N_S\ge40$.

\subsection{Euler characteristic approximation}\label{sec:sim:ec}

\paragraph{Single scale.} On $300$ CSR patterns, we compare the proportion of patterns whose maximum of the order-0 field at one scale on a fine map exceeds $t$ with the prediction $2\sum_j\L_j\rho_j(t)$ (\cref{tab:ec_single}). At the thresholds used in practice, the formula is exact to within simulation error. At $t=3.5$ it overestimates, as expected: the expected Euler characteristic approximates the exceedance probability only at high thresholds. A Bonferroni correction over the same grid would give $t=4.36$, which is conservative.

\begin{table}[t]
\centering
\caption{Exceedance probability of the maximum of the order-0 field at one scale, $300$ CSR patterns: prediction of \cref{thm:ec} against observed proportion with $95\,\%$ confidence interval.}
\label{tab:ec_single}
\begin{tabular}{ccc}
\toprule
Threshold $t$ & Predicted & Observed\\
\midrule
4.14 & 0.050 & $0.053\pm0.025$\\
4.00 & 0.084 & $0.087\pm0.032$\\
3.50 & 0.484 & $0.333\pm0.053$\\
\bottomrule
\end{tabular}
\end{table}

\begin{figure}[t]
\centering
\includegraphics[width=\textwidth]{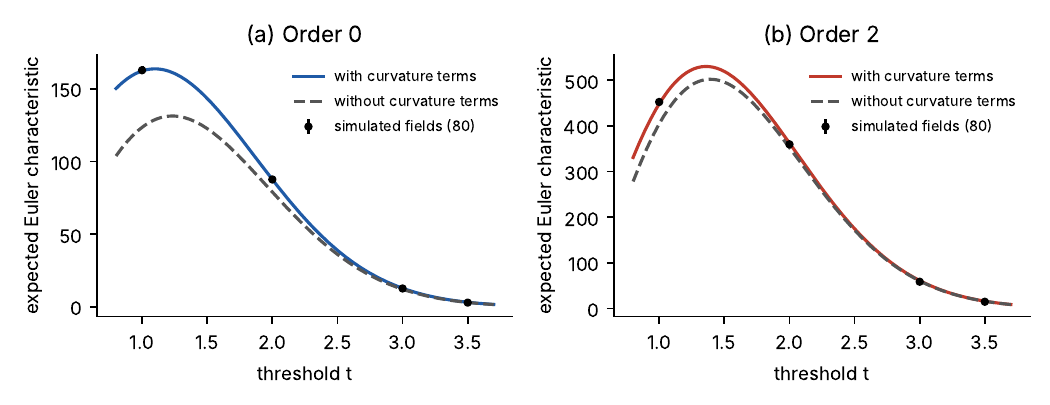}
\caption{Expected Euler characteristic of the excursion sets of simulated Gaussian fields as a function of the threshold (points with $\pm2$ standard errors), against \cref{thm:ec} with the curvature terms of \cref{prop:hyperbolic} (solid line) and without them (dashed line). (a) Order~0. (b) Order~2.}
\label{fig:ec}
\end{figure}

\paragraph{Curvature terms.} To check \cref{prop:hyperbolic} without the sampling error of Poisson patterns, we simulate the exact Gaussian limit of each field: white noise smoothed by the kernel of the field (the Gaussian kernel for order~0, the influence function of \cref{thm:clt} for order~2) and standardised, on a grid of $512\times512$ pixels. We keep an interior window of side $416$ pixels ($392$ for order~2), free of edge effects, with $\sigma$ from $4$ to $16$ pixels (order~0) or from $4$ to $10$ pixels (order~2), and $80$ fields. We compare the mean Euler characteristic of the excursion set, computed on the cubical complex, with the formula of \cref{thm:ec} (\cref{tab:ec_curv,fig:ec}). Both curvature terms are necessary: without them, the error reaches $24\,\%$ at $t=1$. At high thresholds they matter little, and the slight excess of the formula for order~2 comes from the pixel grid, which misses the peaks of a rough field.

\begin{table}[t]
\centering
\caption{\Cref{prop:hyperbolic}: mean Euler characteristic of excursion sets of simulated Gaussian fields ($80$ fields, interior window) against \cref{thm:ec} without and with the curvature terms of $\L_1$. Uncertainties are standard errors.}
\label{tab:ec_curv}
\begin{tabular}{cc ccc}
\toprule
Order & $t$ & Observed & Without curvature & With curvature\\
\midrule
0 & 1 & $162.7\pm1.3$ & 123.5 & 162.3\\
0 & 2 & $87.6\pm0.8$ & 79.0 & 87.7\\
0 & 3 & $12.7\pm0.4$ & 12.1 & 12.8\\
\midrule
2 & 1 & $452.5\pm1.8$ & 404.4 & 448.3\\
2 & 2 & $359.7\pm1.5$ & 352.6 & 362.4\\
2 & 3 & $58.5\pm0.7$ & 60.1 & 60.9\\
\bottomrule
\end{tabular}
\end{table}

\paragraph{Exact edges.} Same simulation, but with white noise set to zero outside a square window of side $384$ pixels, as for a Poisson process restricted to $W$. The field is standardised exactly up to the edge (Campbell variance for order~0; linearised field of the delta method standardised by $s_Z(x)$ for order~2), with $80$ fields for order~0 and $60$ for order~2 (\cref{tab:ec_edge}). At thresholds between $2$ and $3.5$, the exact edge metric reduces the discrepancy, by about one half for order~2. At $t=1$, where $\L_1$ weighs most, a discrepancy of at most $3\,\%$ remains, which corresponds to the edge terms of $\L_1$ that are not computed.

\begin{table}[t]
\centering
\caption{\Cref{prop:edgemetric}: mean Euler characteristic of excursion sets of simulated Gaussian fields in a window with edges ($80$ fields for order~0, $60$ for order~2), against \cref{thm:ec} with the interior metric and with the exact edge metric.}
\label{tab:ec_edge}
\begin{tabular}{cc ccc}
\toprule
Order & $t$ & Observed & Interior metric & Exact edge metric\\
\midrule
0 & 1 & $138.4\pm1.3$ & 139.2 & 141.3\\
0 & 2 & $73.7\pm0.8$ & 74.9 & 74.3\\
0 & 3 & $10.4\pm0.4$ & 11.0 & 10.8\\
0 & 3.5 & $2.8\pm0.2$ & 2.7 & 2.7\\
\midrule
2 & 1 & $438.8\pm2.2$ & 430.8 & 431.9\\
2 & 2 & $338.1\pm1.7$ & 348.0 & 342.6\\
2 & 3 & $56.3\pm0.9$ & 58.5 & 57.3\\
2 & 3.5 & $14.0\pm0.5$ & 15.1 & 14.8\\
\bottomrule
\end{tabular}
\end{table}

\subsection{Level of the multi-scale test}\label{sec:sim:size}

\paragraph{Contribution of each component.} \Cref{tab:size_steps} shows how each component of the method brings the order-2 test to its nominal level under CSR (false alarms over $200$ to $300$ patterns). The first row uses an edge band of $6\sigma$, close to the treatment of the first paper, and no tail correction: it discards much of the data and lets the heavy tails at low $N$ exceed the threshold. The exact edge correction halves the false alarms; the Cornish--Fisher correction brings them below the level; the projection for the estimated intensity and the refined maximum bring them back to the level.

\begin{table}[t]
\centering
\caption{Rejection rate of the order-2 multi-scale test under CSR at nominal level $5\,\%$, as the components of the method are added ($200$ to $300$ patterns per cell).}
\label{tab:size_steps}
\begin{tabular}{p{9.6cm}cc}
\toprule
Version of the order-2 test & Square & L-shaped window\\
\midrule
Edge band of $6\sigma$, $N_S\ge30$, no tail correction & 0.143 & --\\
Exact edge correction (\cref{prop:edge}) & 0.070 & 0.090\\
$+$ Cornish--Fisher correction (\cref{sec:finite}) & 0.020 & 0.020\\
$+$ estimated intensity (\cref{prop:projection}) and refined maximum (\cref{lem:parabola}) & 0.053 & 0.033\\
\bottomrule
\end{tabular}
\end{table}

\begin{figure}[t]
\centering
\includegraphics[width=0.8\textwidth]{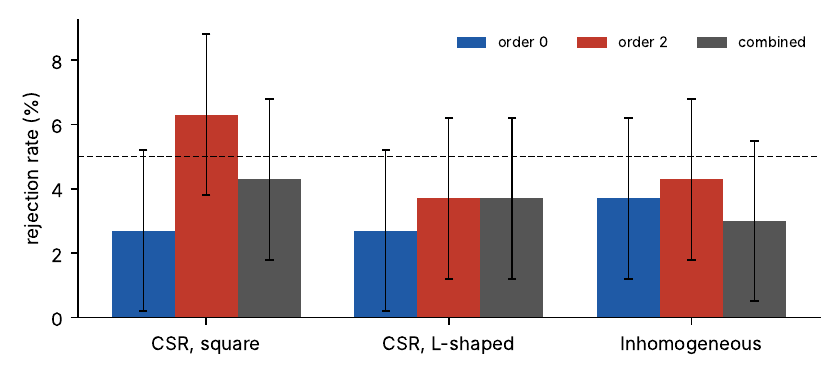}
\caption{Rejection rate of the complete multi-scale test at nominal level $5\,\%$ (dashed line), $300$ patterns per setting; error bars are $95\,\%$ confidence half-widths.}
\label{fig:size}
\end{figure}

\paragraph{Complete procedure.} \Cref{tab:size_final,fig:size} report the rejection rates of the complete procedure, with the analytic finite-sample constants of \cref{prop:finite} and the exact intrinsic volumes of \cref{prop:hyperbolic,prop:edgemetric}, compared with the same procedure using simulated finite-sample constants and the interior intrinsic volumes. The patterns and seeds are the same in both columns ($300$ patterns per setting). The L-shaped window is the union of $[0,1]\times[0,0.5]$ and $[0,0.5]\times[0.5,1]$.

\begin{table}[t]
\centering
\caption{Rejection rate (\%) of the complete multi-scale test at nominal level $5\,\%$, $300$ patterns per setting ($\pm2.5$ points). ``Interior'': simulated finite-sample constants and intrinsic volumes without curvature and edge terms. ``Exact'': \cref{prop:finite,prop:hyperbolic,prop:edgemetric}. Same patterns and seeds in both columns.}
\label{tab:size_final}
\begin{tabular}{l cc cc cc}
\toprule
& \multicolumn{2}{c}{Order 0} & \multicolumn{2}{c}{Order 2} & \multicolumn{2}{c}{Combined}\\
\cmidrule(lr){2-3}\cmidrule(lr){4-5}\cmidrule(lr){6-7}
Setting & Interior & Exact & Interior & Exact & Interior & Exact\\
\midrule
CSR, square & 2.3 & 2.7 & 5.3 & 6.3 & 4.3 & 4.3\\
CSR, L-shaped window & 2.3 & 2.7 & 3.3 & 3.7 & 3.3 & 3.7\\
Estimated trend & 2.7 & 3.7 & 4.0 & 4.3 & 2.3 & 3.0\\
\bottomrule
\end{tabular}
\end{table}

No rejection rate differs significantly from $5\,\%$ in any setting. The exact intrinsic volumes bring the order-0 test closer to its nominal level in all three settings, as predicted by \cref{prop:edgemetric}. Over the $900$ patterns pooled, the order-0 test remains slightly conservative ($3.0\,\%\pm0.6$); the edge metric explained part of the gap, and the rest is not identified. Two further series with independent seeds give, under CSR in the square ($200$ patterns), $1.5\,\%$, $4.0\,\%$ and $2.5\,\%$ for the order-0, order-2 and combined tests, and under the estimated trend ($200$ patterns), $4.0\,\%$, $6.5\,\%$ and $3.5\,\%$; a series of $700$ patterns under the estimated trend gives $4.0\,\%$ and $4.6\,\%$ for the two orders. The combined test is conservative by construction (Bonferroni).

\subsection{Power against clusters on a CSR background}\label{sec:sim:powercsr}

\begin{figure}[t]
\centering
\includegraphics[width=\textwidth]{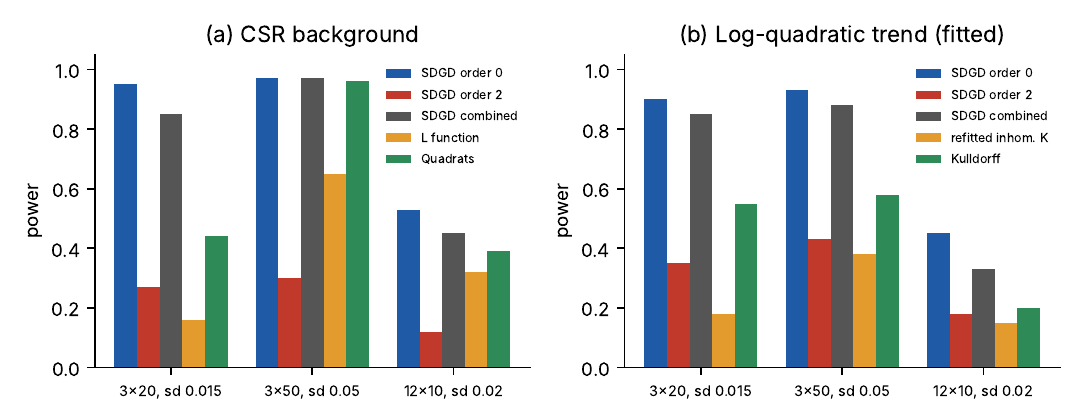}
\caption{Power at nominal level $5\,\%$ against added clusters. (a) CSR background (\cref{tab:power_csr}). (b) Log-quadratic trend, fitted by maximum likelihood (\cref{tab:power_trend}); only methods that hold their level under the trend are shown.}
\label{fig:power}
\end{figure}

\Cref{tab:power_csr} and \cref{fig:power}(a) report the power against added clusters on a CSR background, with $60$ to $100$ patterns per row. This first series uses the grid maximum, before the parabolic refinement, which makes the SDGD tests slightly conservative. In a second series with the refined maximum ($40$ patterns), for three clusters of $50$ points with standard deviation $0.05$, the power is $1.00$ for the order-0 field, $0.35$ for the order-2 field, $1.00$ for the combined test and $0.95$ for Kulldorff's scan statistic.

\begin{table}[t]
\centering
\caption{Power at nominal level $5\,\%$ against clusters added to a CSR background ($60$ to $100$ patterns per row; SDGD with grid maximum).}
\label{tab:power_csr}
\begin{tabular}{l ccc cc}
\toprule
Added clusters & SDGD 0 & SDGD 2 & SDGD comb. & $L$-function & Quadrats\\
\midrule
None (level) & 0.047 & 0.040 & 0.047 & 0.060 & 0.055\\
$3\times20$ points, s.d.\ $0.015$ & 0.95 & 0.27 & 0.85 & 0.16 & 0.44\\
$3\times50$ points, s.d.\ $0.05$ & 0.97 & 0.30 & 0.97 & 0.65 & 0.96\\
$12\times10$ points, s.d.\ $0.02$ & 0.53 & 0.12 & 0.45 & 0.32 & 0.39\\
\bottomrule
\end{tabular}
\end{table}

Against clusters, which are excesses of points, the order-0 field dominates: it detects $1.7$ to $6$ times more often than the $L$-function on small and weak clusters, and at least as often as quadrat counts. The order-2 field alone is less powerful than the global tests in these scenarios. It is not designed as a cluster detector; its role is described in \cref{sec:sim:shapes}.

\subsection{Inhomogeneous background}\label{sec:sim:inhom}

\paragraph{Level under the trend alone.} \Cref{tab:level_trend} reports the rejection rates under the trend model, without clusters. Under the CSR null, a smooth trend alone is rejected almost always by both orders; this illustrates question Q5 of \cref{sec:intro}. With the estimated trend and the corrections of \cref{sec:sampling,sec:finite}, both orders are at their level. The refitted inhomogeneous $K$-function and Kulldorff's scan statistic with a refitted model are also at their level. Without refitting, the inhomogeneous $K$-function is very conservative; inhomogeneous quadrat counts exceed the level, because they ignore the estimation of the intensity.

\begin{table}[t]
\centering
\caption{Rejection rate at nominal level $5\,\%$ under the trend model without clusters.}
\label{tab:level_trend}
\begin{tabular}{lcc}
\toprule
Method & Patterns & Rejection\\
\midrule
SDGD order 0, CSR null & 150 & 1.000\\
SDGD order 2, CSR null & 150 & 0.933\\
SDGD order 0, estimated trend, refined maximum & 400 & 0.050\\
SDGD order 2, estimated trend, refined maximum & 400 & 0.050\\
Inhomogeneous $K$, no refitting ($19$ simulations) & 150 & 0.000\\
Inhomogeneous $K$, refitted ($39$ simulations) & 200 & 0.050\\
Inhomogeneous quadrats & 150 & 0.127\\
Kulldorff, refitted model ($49$ simulations) & 200 & 0.060\\
\bottomrule
\end{tabular}
\end{table}

\paragraph{Power under the trend.} \Cref{tab:power_trend} and \cref{fig:power}(b) report the power against clusters added to the trend ($60$ patterns; $40$ patterns with another series of seeds for Kulldorff and for the second SDGD column). Among the tests that hold their level, the order-0 field is the most powerful: $1.6$ to $2.3$ times Kulldorff's scan statistic, and $2.4$ to $5$ times the refitted inhomogeneous $K$-function. Inhomogeneous quadrat counts have a higher apparent power on weak clusters, but it is not comparable, since their actual level is $12.7\,\%$.

\begin{table}[t]
\centering
\caption{Power at nominal level $5\,\%$ against clusters added to the log-quadratic trend ($60$ patterns; Kulldorff and SDGD~0 (2): $40$ patterns with independent seeds). ``Quadr.\ inh.'' does not hold its level (\cref{tab:level_trend}).}
\label{tab:power_trend}
\small
\begin{tabular}{l ccc cc cc c}
\toprule
& \multicolumn{3}{c}{SDGD} & \multicolumn{2}{c}{Inhom.\ $K$} & & & SDGD 0\\
\cmidrule(lr){2-4}\cmidrule(lr){5-6}
Added clusters & 0 & 2 & comb. & refit. & no refit. & Quadr.\ inh. & Kulldorff & (2)\\
\midrule
$3\times20$, s.d.\ $0.015$ & 0.90 & 0.35 & 0.85 & 0.18 & 0.00 & 0.67 & 0.55 & 0.88\\
$3\times50$, s.d.\ $0.05$ & 0.93 & 0.43 & 0.88 & 0.38 & 0.05 & 0.87 & 0.58 & 0.90\\
$12\times10$, s.d.\ $0.02$ & 0.45 & 0.18 & 0.33 & 0.15 & 0.00 & 0.55 & 0.20 & 0.45\\
\bottomrule
\end{tabular}
\end{table}

\paragraph{Unmodelled or misspecified trend.} With $40$ patterns without clusters: under $\log\lambda=2.5\,x$ tested against CSR, both orders reject $100\,\%$ of the patterns; with a fitted log-linear or log-quadratic trend, $7\,\%$ each. Under the step $\log\lambda=2.5\tanh\{6(x-1/2)\}$, which a polynomial of degree $2$ fits poorly, the order-0 test rejects $100\,\%$ of the patterns and the order-2 test $47\,\%$. The order-2 field is less sensitive to a misspecified trend, in agreement with \cref{prop:loglinear}, but it is not immune to it: the step has curvature.

\subsection{What the order-2 field detects: shapes with an unchanged number of points}\label{sec:sim:shapes}

\begin{figure}[t]
\centering
\includegraphics[width=0.8\textwidth]{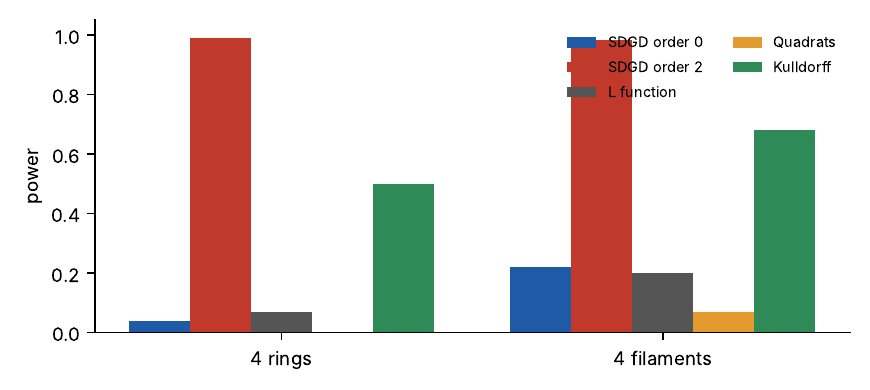}
\caption{Power at nominal level $5\,\%$ against four rings or four filaments that leave the number of points unchanged (\cref{tab:shapes}; midpoints of the ranges).}
\label{fig:shapes}
\end{figure}

\Cref{tab:shapes} and \cref{fig:shapes} report the power against local rearrangements that leave the number of points unchanged, on a CSR background, with $40$ patterns per row; SDGD uses the estimated constant intensity and the refined maximum.

\begin{table}[t]
\centering
\caption{Power at nominal level $5\,\%$ against local rearrangements with an unchanged number of points ($40$ patterns per row; ranges cover two independent series).}
\label{tab:shapes}
\small
\begin{tabular}{l ccccc}
\toprule
Structure & SDGD 0 & SDGD 2 & $L$-function & Quadrats & Kulldorff\\
\midrule
None (level) & 0.00 & 0.05 & -- & -- & --\\
$10$ rings, $R=0.05$ & 0.05 & 1.00 & 0.03 & 0.07 & --\\
$4$ rings, $R=0.05$ & 0.03--0.05 & 0.98--1.00 & 0.07 & 0.00 & 0.50\\
$10$ filaments, $R=0.06$ & 0.50 & 1.00 & 1.00 & 0.35 & --\\
$4$ filaments, $R=0.06$ & 0.15--0.30 & 0.97--1.00 & 0.20 & 0.07 & 0.68\\
$10$ compressions by $2$, $R=0.06$ & 0.85 & 1.00 & -- & -- & --\\
$10$ regular zones, $R=0.07$ & 0.00 & 0.00 & -- & -- & --\\
Micro-clusters, $300\times10$ points, s.d.\ $0.006$ & 1.00 & 1.00 & -- & -- & --\\
\bottomrule
\end{tabular}
\end{table}

A ring keeps the number of points of its disc. The order-0 field, the $L$-function and quadrat counts barely detect it ($0$ to $7\,\%$), Kulldorff's scan statistic detects half of the patterns (it finds the central hollow), and the order-2 field detects $98$ to $100\,\%$. With only four filaments, the order-2 field detects $97$ to $100\,\%$ of the patterns, against $68\,\%$ for the scan statistic, $20\,\%$ for the $L$-function and $15$ to $30\,\%$ for the order-0 field. The results are the same when a log-linear or log-quadratic trend is fitted. None of the tests detects local regularity, which reduces fluctuations instead of creating extreme values.

The sign of the field confirms \cref{prop:sign}. At the centre of the structures ($8$ patterns $\times$ $10$ structures, all scales), $T_2$ is on average $+1.97$ for filaments, $+2.73$ for compressions and $-1.98$ for rings. All exceedances of the threshold are positive for filaments ($29$ out of $29$) and compressions ($108$ out of $108$), and all are negative for rings ($38$ out of $38$).

\subsection{Diagnostics}\label{sec:sim:grid}

\paragraph{Pointwise tail under an estimated trend.} Over $60$ patterns and $607\,313$ values of $T_2$ under the estimated trend: mean $-0.007$, standard deviation $1.001$, skewness $-0.011$; $\P(T_2>3)=0.00129$ and $\P(T_2<-3)=0.00139$ for $0.00135$ under the normal law; at $3.5$, $0.00022$ and $0.00023$ for $0.00023$. The pointwise law is accurate, so the estimation of the intensity does not cause the conservatism of the raw order-2 test.

\paragraph{Grid.} The correlation between grid neighbours at distance $0.5\,\sigma$ is $0.79$ for order~2 and $0.94$ for order~0; between neighbouring scales, $0.90$ and $0.99$. The order-2 field is rough enough for the grid maximum to underestimate the continuous maximum (\cref{prop:grid}).

\begin{figure}[t]
\centering
\includegraphics[width=0.62\textwidth]{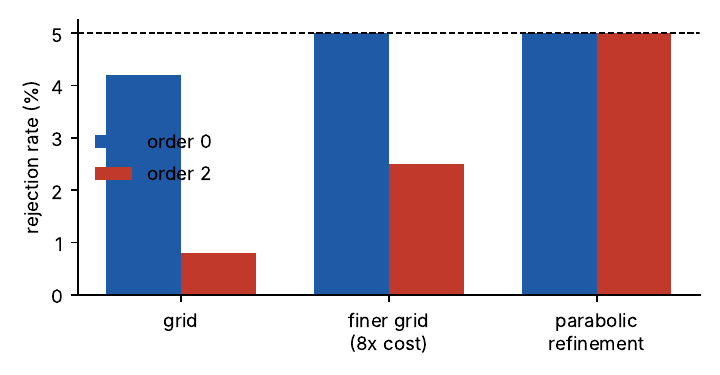}
\caption{Rejection rate under the estimated trend at nominal level $5\,\%$ (dashed line), for the maximum on the standard grid, on a grid twice as fine in each direction ($120$ patterns), and with the parabolic refinement of \cref{lem:parabola} ($400$ patterns).}
\label{fig:grid}
\end{figure}

\paragraph{Finer grid and refined maximum.} \Cref{fig:grid} compares three calibrations under the estimated trend. With a grid twice as fine (step $0.25\,\sigma$ and scales spaced by $\log2/8$; $120$ patterns), the rejection rate of the order-2 test rises from $0.8\,\%$ to $2.5\,\%$ and the mean maximum from $3.77$ to $3.91$, for eight times the computation; that of the order-0 test rises from $4.2\,\%$ to $5.0\,\%$. With the refined maximum of \cref{lem:parabola} ($400$ patterns, same seeds), the rejection rate rises from $3.0\,\%$ to $5.0\,\%$ for order~0 and from $2.8\,\%$ to $5.0\,\%$ for order~2; the mean refined maximum ($3.91$) matches that of the fine grid, at no extra cost.

\paragraph{Independent check by discrete local maxima.} The $p$-value of discrete local maxima of \citet{worsley2005}, applied directly to the grid with the correlations derived from $c_x$ and $c_s$, gives levels of $1.5\,\%$ and $2.5\,\%$ (orders 0 and 2) under CSR, and $2.5\,\%$ and $5.5\,\%$ under the estimated trend, with powers within $2$ to $5$ points of the parabolic refinement (for instance $0.93$ against $0.98$ for rings, and $0.90$ against $0.88$ for clusters under the trend). The two calibrations agree; the discrete $p$-value is slightly more conservative.

\paragraph{Estimated intensity.} The standard deviation of $T_0$ is $0.971$ without the correction of \cref{prop:projection}, $1.017$ with it, and $1.004$ with the true intensity.

%% file: sections/s8_applications.tex
\section{Applications to five real problems}\label{sec:applications}

\subsection{Data and settings}

All data sets come from the R package \pkg{spatstat.data} \citep{spatstatdata}, version 3.1-9, distributed under the GPL ($\ge2$), and are read without R. They cover five domains and windows of various shapes, from rectangles to real non-convex polygons.

\begin{itemize}[leftmargin=2em]
\item \textbf{Tropical forest (\texttt{bei}).} $3\,604$ trees of the species \emph{Beilschmiedia pendula} in a $1\,000\times500$~m plot on Barro Colorado Island (Panama), with two covariates: elevation and slope.
\item \textbf{Temperate forest (\texttt{lansing}).} $2\,251$ trees in Lansing Woods (Michigan), among which $703$ hickories and $514$ maples.
\item \textbf{Mediterranean wildfires (\texttt{clmfires}).} $8\,488$ forest fires in Castilla-La Mancha (Spain), 1998--2007, with their cause; we also analyse separately the fires caused by lightning ($1\,256$) and the intentional fires ($1\,786$). The window is the polygon of the region.
\item \textbf{Boreal wildfires (\texttt{nbfires}).} $7\,108$ fires in New Brunswick (Canada), 1987--2003, in the polygon of the province. Only $4\,781$ have distinct coordinates.
\item \textbf{Gastric tissue (\texttt{mucosa}).} $965$ cells in a section of gastric mucosa.
\end{itemize}

For each data set we use the range of scales of \cref{sec:setting} and run two analyses: under CSR, and under an inhomogeneous null with a log-polynomial of degree $2$ in the coordinates, plus elevation and slope for \texttt{bei}. The competitors are the global $L$-function ($99$ CSR simulations), $8\times8$ quadrat counts, the refitted inhomogeneous $K$-function ($99$ simulations) and inhomogeneous quadrat counts. A $p$-value of $0.01$ for the methods with $99$ simulations is the smallest attainable.

\subsection{Results under CSR}

\begin{table}[t]
\centering
\caption{Real data under CSR. Maximum of $|T|$ (simultaneous threshold at $5\,\%$) and family-wise $p$-value for each order; combined $p$-value; $p$-values of the global $L$-function ($99$ simulations) and of $8\times8$ quadrat counts. Grid maximum, without parabolic refinement. Lansing Woods distances in feet; \texttt{mucosa} in the units of the data set.}
\label{tab:real_csr}
\scriptsize
\setlength{\tabcolsep}{2.6pt}
\begin{tabular}{@{}lrl lll ll@{}}
\toprule
Problem & $n$ & Scales $\sigma$ & Order 0: max (thr.), $p$ & Order 2: max (thr.), $p$ & Comb. $p$ & $L$ & Quadrats\\
\midrule
1. \texttt{bei} & 3\,604 & 21--50 m & 27.0 (4.22), $5\times10^{-155}$ & 30.3 (4.66), $2\times10^{-195}$ & $4\times10^{-195}$ & 0.01 & $<10^{-10}$\\
2a. \texttt{lansing}, all & 2\,251 & 35--83 ft & 3.90 (4.09), 0.10 & 4.09 (4.54), 0.30 & 0.20 & 0.07 & 0.22\\
2b. \texttt{lansing}, hickories & 703 & 62--88 ft & 7.21 (3.72), $6\times10^{-10}$ & 5.75 (4.16), $3\times10^{-5}$ & $10^{-9}$ & 0.02 & $<10^{-10}$\\
2c. \texttt{lansing}, maples & 514 & 73--86 ft & 7.18 (3.59), $4\times10^{-10}$ & 12.3 (3.99), $2\times10^{-30}$ & $4\times10^{-30}$ & 0.01 & $<10^{-10}$\\
3a. \texttt{clmfires}, all & 8\,488 & 5.5--31 km & 25.3 (4.44), $3\times10^{-135}$ & 53.3 (4.87), $<10^{-300}$ & $<10^{-300}$ & 0.01 & $<10^{-10}$\\
3b. \texttt{clmfires}, lightning & 1\,256 & 14--34 km & 21.0 (3.91), $10^{-93}$ & 20.8 (4.37), $8\times10^{-91}$ & $2\times10^{-93}$ & 0.01 & $<10^{-10}$\\
3c. \texttt{clmfires}, intentional & 1\,786 & 12--34 km & 16.7 (4.02), $2\times10^{-58}$ & 12.5 (4.47), $6\times10^{-31}$ & $5\times10^{-58}$ & 0.01 & $<10^{-10}$\\
4. \texttt{nbfires} & 7\,108 & 14--96 km & 23.3 (4.40), $6\times10^{-114}$ & 24.6 (4.83), $3\times10^{-127}$ & $5\times10^{-127}$ & 0.01 & $<10^{-10}$\\
5. \texttt{mucosa} & 965 & 0.052--0.073 & 5.62 (3.82), $2\times10^{-5}$ & 3.22 (4.25), 1 & $3\times10^{-5}$ & 0.01 & $9\times10^{-12}$\\
\bottomrule
\end{tabular}
\end{table}

\Cref{tab:real_csr} reports the results under CSR. These analyses use the grid maximum without the parabolic refinement. Under the inhomogeneous null, the refinement raises the maxima close to the threshold by $0.04$ to $0.09$; it would not take any non-significant maximum of \cref{tab:real_csr} across its threshold, since the smallest gap is $0.19$.

Under CSR almost everything is rejected, as in the first paper. The only exception is Lansing Woods with all species pooled, where no test rejects. However, \cref{sec:sim:inhom} has shown that a rejection under CSR does not distinguish a local structure from a smooth trend. The question of interest is therefore the one addressed in the next subsection.

\begin{sidewaysfigure}
\centering
\includegraphics[width=\textheight]{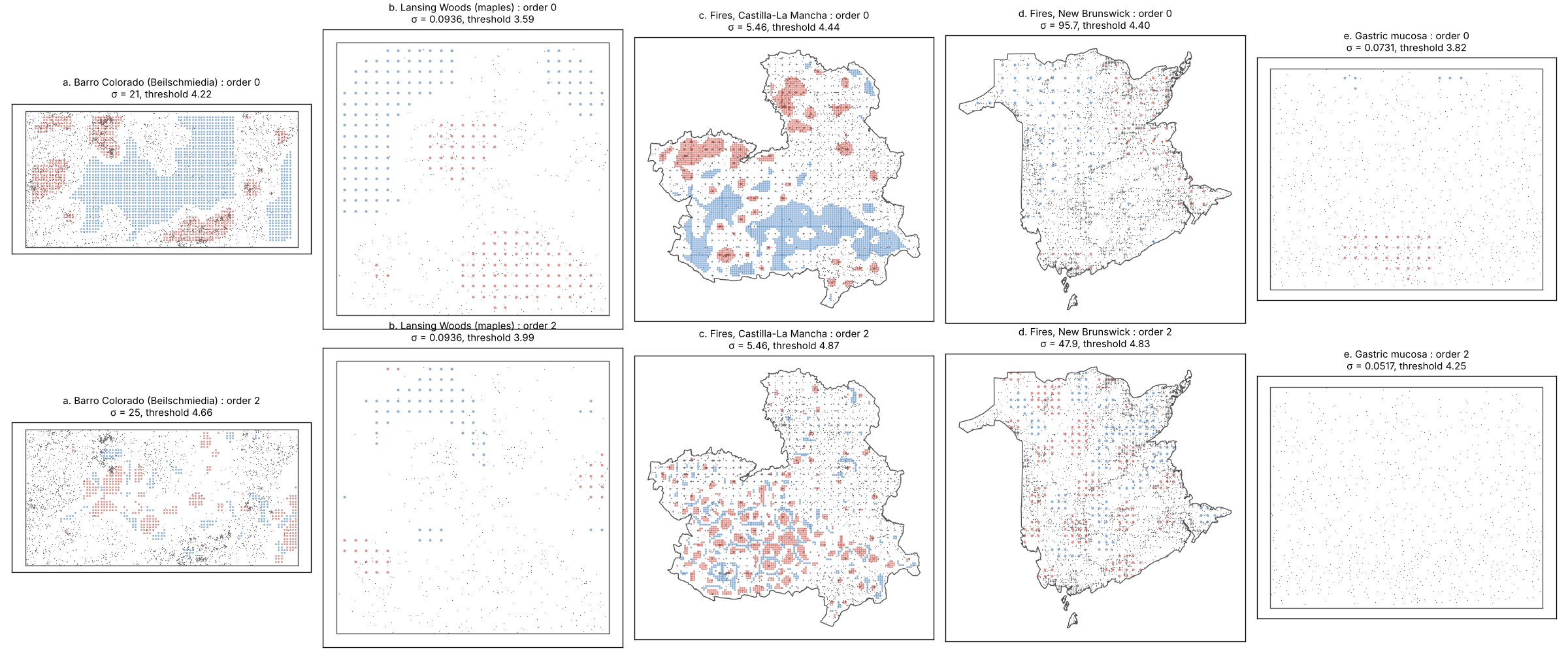}
\caption{Regions flagged under CSR at family-wise level $5\,\%$, order~0 (top) and order~2 (bottom), each at the scale of its maximum: excess or concentration in red, deficit or hollow in blue, points of the pattern in grey.}
\label{fig:real_csr}
\end{sidewaysfigure}

\subsection{Results under the inhomogeneous null}

\begin{table}[t]
\centering
\caption{Real data under the inhomogeneous null (log-quadratic trend in the coordinates; plus elevation and slope for \texttt{bei}). Refined maximum of $|T|$ (threshold) and family-wise $p$-value; combined $p$-value; refitted inhomogeneous $K$-function ($99$ simulations) and inhomogeneous quadrat counts.}
\label{tab:real_inhom}
\scriptsize
\setlength{\tabcolsep}{4pt}
\begin{tabular}{@{}l lll ll@{}}
\toprule
Problem & Order 0: max (thr.), $p$ & Order 2: max (thr.), $p$ & Comb.\ $p$ & Inhom.\ $K$ & Inhom.\ quadrats\\
\midrule
1. \texttt{bei} & 24.2 (4.15), $10^{-123}$ & 19.7 (4.62), $3\times10^{-80}$ & $2\times10^{-123}$ & 0.01 & $<10^{-10}$\\
2a. \texttt{lansing}, all & 3.83 (4.09), 0.13 & 4.14 (4.55), 0.24 & 0.26 & 0.14 & 0.24\\
2b. \texttt{lansing}, hickories & 5.63 (3.66), $9\times10^{-6}$ & 5.53 (4.10), $8\times10^{-5}$ & $2\times10^{-5}$ & 0.01 & $10^{-8}$\\
2c. \texttt{lansing}, maples & 6.43 (3.51), $5\times10^{-8}$ & 6.06 (3.91), $2\times10^{-6}$ & $9\times10^{-8}$ & 0.01 & $10^{-22}$\\
3a. \texttt{clmfires}, all & 30.7 (4.39), $3\times10^{-200}$ & 29.8 (4.84), $6\times10^{-188}$ & $6\times10^{-200}$ & 0.01 & $<10^{-300}$\\
3b. \texttt{clmfires}, lightning & 19.1 (3.79), $8\times10^{-77}$ & 18.2 (4.24), $10^{-68}$ & $2\times10^{-76}$ & 0.01 & $2\times10^{-136}$\\
3c. \texttt{clmfires}, intentional & 17.6 (3.95), $5\times10^{-65}$ & 13.8 (4.41), $3\times10^{-38}$ & $9\times10^{-65}$ & 0.01 & $3\times10^{-122}$\\
4. \texttt{nbfires} & 19.5 (4.36), $3\times10^{-79}$ & 18.0 (4.81), $3\times10^{-66}$ & $6\times10^{-79}$ & 0.01 & $5\times10^{-280}$\\
5. \texttt{mucosa} & 4.06 (3.78), 0.018 & 3.30 (4.21), 1 & 0.037 & 0.05 & 0.012\\
\bottomrule
\end{tabular}
\end{table}

\Cref{tab:real_inhom} reports the results under the inhomogeneous null. Extreme $p$-values (of order $10^{-100}$ and beyond, and those reported as $<10^{-300}$) should be read as ``highly significant'': they lie outside the range in which the Euler characteristic approximation has been checked.

\begin{sidewaysfigure}
\centering
\includegraphics[width=\textheight]{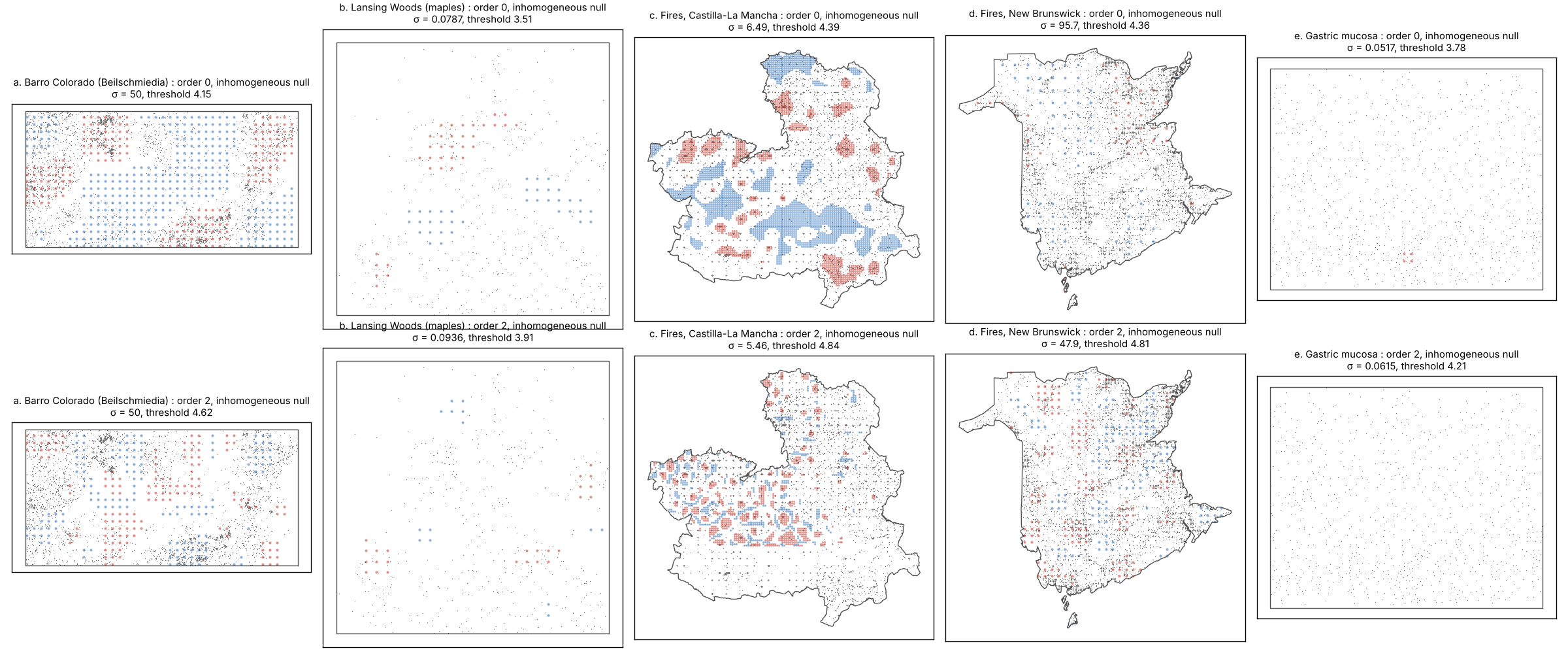}
\caption{The same data under the inhomogeneous null (estimated trend): what remains after the trend is accounted for. Order~0 (top) and order~2 (bottom), at the scale of the maximum; colours as in \cref{fig:real_csr}.}
\label{fig:real_inhom}
\end{sidewaysfigure}

\subsection{Interpretation problem by problem}

\paragraph{Problem 1: at which scales does a tropical tree species aggregate?} Once the response to the terrain (elevation, slope, quadratic trend) is removed, the structure remains very clear, with a maximum at $\sigma=50$~m for both orders. At $\sigma=21$~m, $18.9\,\%$ of the plot is in excess and $17.0\,\%$ in deficit relative to the model. The species therefore aggregates beyond what the available covariates explain, which is consistent with limited seed dispersal or with an unmeasured covariate such as soil or light. Under CSR these two sources of structure could not be separated.

\paragraph{Problem 2: are the species of a forest organised separately?} With all species pooled, no test rejects, with or without trend. Species by species, structure appears, and it persists after the trend is removed (combined $p=2\times10^{-5}$ for hickories and $9\times10^{-8}$ for maples). For hickories, the remaining structure consists of gaps: $4.5$ to $6.9\,\%$ of the window is in deficit, and no region is in excess. Pooling the species masks the organisation of each of them.

\paragraph{Problem 3: where and at which scale do Mediterranean wildfires concentrate?} For all fires, the maximum is at the smallest scale tested ($5.5$ to $6.5$~km): very local hotspots, beyond the regional trend. By cause, the scales differ clearly. Lightning fires peak at $34$~km for both orders, a regional structure consistent with relief and storms, whereas intentional fires peak at $12$~km (order~0) and $17$~km (order~2), more local hotspots. These scale signatures, exploratory under CSR, persist after the trend is removed.

\paragraph{Problem 4: the same question in a boreal forest.} The structure grows with scale: under the inhomogeneous null, the order-0 field peaks at $96$~km and the order-2 field at $48$~km. A caveat applies: $7\,108-4\,781=2\,327$ fires share their coordinates with another fire, probably because of rounding. These duplicates create aggregation at scale zero, which our scales ($14$~km and above) do not see directly but which inflates local counts. A definitive analysis should remove the duplicates or treat them as marks.

\paragraph{Problem 5: the organisation of a tissue.} This is the case in which the null hypothesis changes the conclusion. Under CSR, the order-0 field detects a denser band in the lower part of the section ($p=2\times10^{-5}$), and quadrat counts reject very strongly. Under the quadratic trend, only a borderline signal remains: order~0 $p=0.018$, combined $p=0.037$, refitted inhomogeneous $K$-function $p=0.05$, and less than $1\,\%$ of the section is flagged. Most of the structure was the gradient between the surface and the depth of the tissue. The order-2 field detected nothing even under CSR ($p=1$), as predicted by \cref{prop:loglinear}: a nearly log-linear variation of the intensity does not shift the contrast.

\paragraph{Summary.} Four conclusions out of five persist clearly after the trend is removed; the fifth becomes borderline. The refitted inhomogeneous $K$-function agrees in substance, but it cannot go below $0.01$ with $99$ simulations and says neither where nor at which scale. The SDGD maps give both, with control of the error jointly over all positions and scales.

%% file: sections/s9_discussion.tex
\section{Discussion}\label{sec:discussion}

\subsection{Relation to the first paper}

The present paper is built on the infrastructure introduced in the first paper of the series \citep{mwanza2026}: the Gaussian kernel and its justification by the rigidity theorem, the Tweedie--Miyasawa identities applied exactly to the atomic empirical measure, the inter-scale contrast and its closed-form population level, and the contamination law, which is used in the proof of \cref{prop:sign}. \Cref{tab:comparison} summarises how each component has been extended. The first paper established that the contrast is well defined, interpretable and calibrated in the population sense; the present paper develops the sampling theory and the multiplicity control that turn it into a test of controlled level, adds a second field and extends the null hypothesis.

\begin{table}[t]
\centering
\caption{Components of the method in the first paper \citep{mwanza2026} and in the present extension.}
\label{tab:comparison}
\small
\begin{tabularx}{\textwidth}{@{}>{\raggedright\arraybackslash}p{2.8cm}>{\raggedright\arraybackslash}X>{\raggedright\arraybackslash}X@{}}
\toprule
Component & First paper & Present paper\\
\midrule
Null law & Closed-form population level $M_0=\tanh\log(\sigma_L/\sigma_S)$ with second-order bias correction & Sampling law: centring, bias, variance and inter-scale correlation in closed form (\cref{thm:clt}), exact at the edges (\cref{prop:edge})\\
Pointwise type I error & $0.070$ at nominal $0.05$ & $0.052$ to $0.055$; the difference is explained by the Palm effect (\cref{cor:palm})\\
Multiplicity & Fractions of flagged locations & Simultaneous threshold over position and scale (\cref{thm:ec}), with exact intrinsic volumes\\
Scales & One pair chosen from the data & A whole range fixed by $n$ and $W$, tested jointly\\
Edges & Band of width $3\sigma_L$ removed & Exact correction, no data removed\\
Null hypothesis & CSR & CSR or inhomogeneous Poisson with estimated intensity (\cref{prop:projection,prop:loglinear})\\
Fields & Order 2 (contrast) & Orders 0 and 2, and their combination\\
Interpretation of the contrast & Variance contrast; local dimension & Curvature of the smoothed log-intensity; sign separates concentrations from hollows (\cref{prop:sign})\\
Limit theory & Pointwise & Functional convergence in $C(\M)$ with an explicit rate (\cref{thm:fclt})\\
Evaluation & Level against quadrat counts and the Clark--Evans test & Level and power against the $L$- and $K$-functions, quadrat counts and Kulldorff's scan statistic\\
Real data & Californian seismicity; SDSS galaxies & Forests, wildfires and tissue, under CSR and under a trend\\
Software & -- & Python package \pkg{sdgd} (GitHub, PyPI)\\
\bottomrule
\end{tabularx}
\end{table}

The estimator of local dimension and the detectability threshold of the first paper concern classification of the local structure rather than testing. They remain valid and complement the present procedure: once a region is flagged by the simultaneous test, the local covariance spectrum of the first paper describes its dimension.

\subsection{Positioning}

The order-0 field alone is not new in principle. The maximum over position and scale of a field smoothed by a Gaussian kernel goes back to \citet{siegmundworsley1995}, and the variance of smoothed residuals under a fitted Poisson model to \citet{baddeley2005,baddeley2008}; see also the residual diagnostics of \citet{baddeley2011}. Our contribution for this field is the complete assembly for point patterns, with exact edges, an estimated intensity, finite-sample corrections, the hyperbolic geometry of the parameter space and a validation, all without simulation. The order-2 field, its sampling law, its metric constants and its geometric interpretation are, to our knowledge, new.

Compared with existing simulation-free tests for point patterns \citep{langmarcon2013,zengzimmerman2025}, the procedure is local and multi-scale, and it accepts an inhomogeneous null. Compared with Kulldorff's scan statistic, it is more powerful under a trend and against rearrangements that preserve the number of points, at least as powerful against clusters under CSR, and it requires no simulation. Scans of Poisson random fields with analytic $p$-values \citep{zhang2014} and continuous testing of Poisson intensities \citep{picard2017} are close in spirit; a numerical comparison with these procedures remains to be done. Significance in scale space for density estimates \citep{godtliebsen2002} addresses a related question for derivatives of a kernel density estimate, with a calibration that does not account for the edges of a non-convex window. Finally, global envelope tests \citep{myllymaki2017} provide a rigorous calibration of functional summary statistics by simulation; they answer the global question, whereas our procedure answers the local one.

\subsection{Limitations}

We list the limitations of the method as it stands, by order of importance for its use.

\begin{enumerate}[label=\arabic*.,leftmargin=2em]
\item \emph{Poisson null hypotheses only.} The procedure does not apply as it stands against an aggregated null hypothesis, such as a Cox or Neyman--Scott process, because \cref{prop:campbell} no longer holds. A rejection therefore indicates a departure from the chosen Poisson model, which may be either a local structure or a global interaction.
\item \emph{Dependence on the trend model.} As for every test of this type, trend and local structure are separated only through the chosen model: an overly flexible model absorbs clusters, and an overly rigid one creates them (\cref{sec:sim:inhom}, misspecified step).
\item \emph{Incomplete second-order theory.} The asymptotic validity of the test is proved (\cref{thm:fclt}), with a generic rate $N^{-1/6}$ that is not sharp. The finite-sample corrections are analytic (\cref{prop:order0,prop:finite}). Two second-order approximations remain: one of the three skewness parameters of the Euler characteristic expansion is not reproduced by the Cornish--Fisher correction (\cref{prop:cornish}, relative effect of order $\gamma/t$), and the mixed cumulants of the order-2 field have not been computed.
\item \emph{Edge terms of $\L_1$.} The curvature terms of $\L_1$ are exact in the interior (\cref{prop:hyperbolic}); those of the edge band (dihedral angle, curvature of the metric) are not computed. Their effect is below $3\,\%$ of the expected Euler characteristic at $t=1$ and negligible at the thresholds used in practice.
\item \emph{Residual conservatism of the order-0 test.} Its rejection rate is $3.0\,\%\pm0.6$ for a nominal $5\,\%$ over $900$ patterns with the complete theory. The edge metric explained part of the gap; the rest is not identified.
\item \emph{Grid refinement.} \Cref{lem:parabola,prop:grid} bound the error of the parabolic refinement and show that it does not grow with the threshold; the bound involves the off-diagonal terms of the Hessian, which are controlled only in probability.
\item \emph{Local regularity.} None of the tests studied, including ours, detects local regularity with an unchanged number of points, because it reduces fluctuations instead of creating extreme values.
\item \emph{Dimension and scale ratio.} The theorems hold for general $d$, but the experiments are in $d=2$, and the metric constants of the order-2 field are tabulated for $r=1/2$ in the software. The order-2 constants and the Cornish--Fisher constants remain to be computed for $d=3$.
\item \emph{Data of the first paper.} We have not reanalysed the Californian seismicity and the SDSS galaxies of the first paper with the new procedure. This is the first reanalysis to be carried out, with a trend model adapted to each catalogue.
\end{enumerate}

\subsection{Future work}

Several extensions follow directly from the present results.

\begin{enumerate}[label=\arabic*.,leftmargin=2em]
\item \emph{Complete second-order calibration.} The mixed cumulants of the order-2 field and the missing skewness parameter of \cref{prop:cornish} would give a complete Cornish--Fisher correction of the threshold.
\item \emph{Sharp rate.} A rate $N^{-1/2}$ up to logarithmic factors is expected in \cref{thm:fclt}, through an Edgeworth expansion of the maximum; the edge constants of $\L_1$ would complete the geometry.
\item \emph{Non-Poisson null hypotheses.} Conditioning or Palm arguments may extend the procedure to log-Gaussian Cox processes, for which the first and second moment measures are explicit.
\item \emph{The order-1 field.} The local mean $\mu_\sigma$ of the first paper detects gradients that the order-2 field ignores (\cref{prop:loglinear}); its sampling law follows from the same Campbell integrals.
\item \emph{Three dimensions and curved surfaces.} Galaxy catalogues and seismic swarms are three-dimensional; patterns on the sphere or on a road network require the metric of the underlying manifold.
\item \emph{Marked patterns.} For multitype patterns (species, causes of fires), a contrast between types at each scale would test local segregation.
\item \emph{Comparisons.} A numerical comparison with the analytic scans of Poisson random fields \citep{zhang2014,picard2017} and with global envelope tests \citep{myllymaki2017} would complete the evaluation.
\end{enumerate}

%% file: sections/s10_conclusion.tex
\section{Conclusion}\label{sec:conclusion}

The first paper of this series showed that the Tweedie--Miyasawa identities, applied exactly to a point pattern, yield an inter-scale contrast whose level under complete spatial randomness is given by a formula. The present paper has developed the elements that turn this contrast into a test: a sampling law, a control of multiplicity over positions and scales, an exact treatment of edges and a realistic null hypothesis, all without simulation. It has added a second field, the weighted count, which detects what the contrast does not.

The result is a procedure that states where and at which scale a pattern departs from a Poisson model, homogeneous or not, with an error controlled jointly over all positions and scales. The two fields play distinct roles. The order-0 field answers the question ``how many'', and it is the most powerful cluster detector in our comparison. The order-2 field answers the question ``which shape'': it detects rings and filaments that the other tests miss, and its sign tells which. On real data, the inhomogeneous null changes the reading: the local structure persists in four problems out of five and nearly disappears in the fifth, where it was mostly a gradient.

\section*{Code and data availability}
\sloppy

The method is implemented in the Python package \pkg{sdgd}, released under the MIT licence at \url{https://github.com/OBRIEN1000/sdgd} and on the Python Package Index at \url{https://pypi.org/project/sdgd/} (\texttt{pip install sdgd}). The directory \texttt{reproduce/} of the repository contains every script and result file behind the tables and figures, with fixed seeds (\cref{app:repro}). The real data sets are those of the R package \pkg{spatstat.data}, version 3.1-9 \citep{spatstatdata}, available on CRAN.

\fussy
\section*{Acknowledgements}

The authors thank the maintainers of \pkg{spatstat} and \pkg{spatstat.data} for making the data sets used in \cref{sec:applications} publicly available.

\section*{Declaration of generative AI and AI-assisted technologies in the writing process}

During the preparation of this work the authors used Claude (Anthropic) to assist with the mathematical derivations, the implementation of the software and of the simulation and analysis code, the analysis of the data, and the drafting and language editing of the manuscript. After using this tool, the authors reviewed, verified and edited all derivations, code, results and text as needed, and take full responsibility for the content of the published article.

%% file: sections/appendix.tex
\section{Calculations for \texorpdfstring{\cref{thm:clt}}{Theorem 3.2}}\label{app:clt}

Throughout this appendix the kernel is untruncated, the intensity is $\rho$ and the evaluation point is in the interior. We write $\sigma=\sigma_S$, $\sigma_L=\sigma/r$ and $\E B_\sigma=\rho(2\pi\sigma^2)^{d/2}$.

\paragraph{Inter-scale covariance.} The product $w_Sw_L=\exp\{-|u|^2(1+r^2)/(2\sigma^2)\}$ is proportional to a Gaussian density with variance $s^2=\sigma^2/(1+r^2)$ per coordinate and total mass $(2\pi s^2)^{d/2}$. Under this density, $|u|^2$ has mean $ds^2$ and variance $2ds^4$. Hence
\[
\int w_Sw_L\,(|u|^2-d\sigma^2)(|u|^2-d\sigma^2/r^2)\,\dd u=(2\pi s^2)^{d/2}\big[2ds^4+(ds^2-d\sigma^2)(ds^2-d\sigma^2/r^2)\big].
\]
Now $ds^2-d\sigma^2=-d\sigma^2r^2/(1+r^2)$ and $ds^2-d\sigma^2/r^2=-d\sigma^2/\{r^2(1+r^2)\}$, whose product is $d^2\sigma^4/(1+r^2)^2$. The bracket therefore equals $d(d+2)\sigma^4/(1+r^2)^2$. Multiplying by $\rho$ and dividing by $d\sigma^2\,\E B_S\cdot d\sigma_L^2\,\E B_L$ gives
\[
\Cov\Big(\frac{\delta V_S}{\E V_S},\frac{\delta V_L}{\E V_L}\Big)=\frac{d+2}{d}\,\frac{r^{d+2}(1+r^2)^{-d/2-2}}{\rho(2\pi\sigma^2)^{d/2}}.
\]
The variances are $\kappa/N_S$ and $\kappa/N_L$ with $N_L=N_Sr^{-d}$, so that $\{\Var_S\Var_L\}^{1/2}=\kappa r^{d/2}/\{\rho(4\pi\sigma^2)^{d/2}\}$. The ratio is
\[
\rho_{SL}=4\cdot2^{d/2}\,r^{d/2+2}(1+r^2)^{-d/2-2}=\Big(\frac{2r}{1+r^2}\Big)^{d/2+2}.
\]
For $d=2$ and $r=1/2$, $\rho_{SL}=0.8^3=0.512$ and $s_Z^2=0.0923/N_S$, that is $s_Z=0.304/\sqrt{N_S}$. For $r=1/3$, $\rho_{SL}=0.6^3=0.216$ and $s_Z=0.348/\sqrt{N_S}$.

\paragraph{Cancellation of the biases of $V$.} In the interior and without truncation, $\E A=d\sigma^2\,\E B$, $\Cov(A,B)=\rho\int w^2|u|^2=(d\sigma^2/2)\,\rho(\pi\sigma^2)^{d/2}$ and $\Var B=\rho(\pi\sigma^2)^{d/2}$. A second-order expansion gives
\[
\E\Big[\frac AB\Big]=\frac{\E A}{\E B}-\frac{\Cov(A,B)}{(\E B)^2}+\frac{\E A\,\Var B}{(\E B)^3}+O(N^{-2})=d\sigma^2+\frac{d\sigma^2}{2N_\sigma}+O(N^{-2}),
\]
since $\rho(\pi\sigma^2)^{d/2}/(\E B)^2=1/N_\sigma$. Similarly, $\E D=0$ and $\E|D|^2=\rho\int w^2|u|^2=(d\sigma^2/2)\,\rho(\pi\sigma^2)^{d/2}$, so that $\E[|D|^2/B^2]=d\sigma^2/(2N_\sigma)+O(N^{-2})$. The two terms of order $1/N$ cancel, and $\E V=d\sigma^2+O(N^{-2})$.

\paragraph{Bias of the logarithm.} With $\E V=d\sigma^2+O(N^{-2})$ and $\Var(V)/(\E V)^2=\kappa/N_\sigma+O(N^{-2})$, a second-order expansion of the logarithm gives $\E\log V_\sigma=\log(d\sigma^2)-\kappa/(2N_\sigma)+O(N^{-2})$. Hence $\E Z=-\log r+\tfrac\kappa4(N_S^{-1}-N_L^{-1})+O(N_S^{-2})$, which is $Z_0+\beta$ in \eqref{eq:clt}.

\section{Proof of \texorpdfstring{\cref{cor:palm}}{Corollary 3.3}}\label{app:palm}

The added point changes $B$ into $B+1$ and leaves $A$ and $D$ unchanged, since its displacement from the evaluation point is zero. Hence
\[
V'=\frac A{B+1}-\frac{|D|^2}{(B+1)^2}=V\Big(1-\frac1B\Big)+O(B^{-2}),
\]
and $\log V'-\log V\approx-1/\E B$. For $Z=\tfrac12(\log V_L-\log V_S)$, $\Delta Z\approx\tfrac12(1/\E B_S-1/\E B_L)=\tfrac12(1-r^d)/\E B_S$, since $\E B_L=r^{-d}\E B_S$. With $\E B_S=2^{-d/2}N_S$, $\Delta Z=2^{d/2-1}(1-r^d)/N_S$. For $d=2$ and $r=1/2$, $\Delta Z=0.75/N_S$ and $\Delta Z/s_Z=2.47/\sqrt{N_S}$; for $r=1/3$, $\Delta Z=0.889/N_S$ and $\Delta Z/s_Z=2.56/\sqrt{N_S}$.

\section{Computation of the Campbell integrals}\label{app:campbell}

Let $\Lambda$ be sampled on a regular grid of mesh $h=\sigma_{\min}/4$ covering the bounding box of $W$, with $\Lambda=0$ outside $W$. For a kernel $k(u)$, the map $x\mapsto\int k(y-x)\Lambda(y)\,\dd y$ is the correlation of $\Lambda$ with $k$, and is computed on the grid by one fast Fourier transform with zero padding. The kernels needed are, for a multi-index $\alpha$,
\begin{itemize}[leftmargin=2em]
\item $w_\sigma(u)\,u^\alpha$ with $|\alpha|\le2$, for the means $\E B$, $\E D$ and $\E A$;
\item $w_\sigma^2(u)\,u^\alpha$ with $|\alpha|\le4$, for the covariances between $B$, $D$ and $A$ at one scale, and $w_\sigma^3$ for the skewness of the order-0 field;
\item $w_\sigma(u)\,w_{\sigma/r}(u)\,u^\alpha$ with $|\alpha|\le4$, for the covariances between the two scales;
\item $w_\sigma(u)\,z(x+u)$ for the vector $b$ of \cref{prop:projection}, one per covariate.
\end{itemize}
The maps are then interpolated at the evaluation nodes. The delta method of \cref{prop:edge} uses the gradient and the Hessian of $g$, which are rational functions of the means and are computed in closed form. The finite-sample constants of \cref{prop:finite} additionally require the third derivatives of $g$ and the third-order cumulants $\int f_if_jf_k\Lambda$, which are evaluated in the interior by quadrature in polar coordinates.

\section{Reproducibility}\label{app:repro}

All results were obtained with fixed random seeds. The scripts and their outputs are in the directory \texttt{reproduce/} of \url{https://github.com/OBRIEN1000/sdgd}; \cref{tab:repro} lists the correspondence. The research scripts import the research versions of the modules from that directory; the installed package \pkg{sdgd} contains copies of the same modules in \texttt{src/sdgd/\_core}. The real data are read from the \texttt{data/} directory of the source archive of \pkg{spatstat.data} 3.1-9 downloaded from CRAN, for instance
\begin{lstlisting}[language=bash]
pip install numpy scipy shapely sympy rdata matplotlib
cd reproduce
python3 size_final.py --reps 300 --procs 4
python3 -I apply_inhom_en.py /path/to/spatstat.data/data fig_inhom.png
\end{lstlisting}

\begin{table}[ht]
\centering
\caption{Correspondence between the results of the paper and the scripts of the directory \texttt{reproduce/}.}
\label{tab:repro}
\scriptsize
\begin{tabularx}{\textwidth}{@{}>{\raggedright\arraybackslash}p{4.6cm}>{\raggedright\arraybackslash}p{4.7cm}X@{}}
\toprule
Result & Scripts & Output files\\
\midrule
\Cref{thm:clt,cor:palm}, \cref{tab:constants,tab:pointwise} & \texttt{sdgd\_null.py} & \texttt{results\_main.txt}\\
\Cref{prop:finite}, \cref{fig:finite} & \texttt{order2\_constants.py}, \texttt{order2\_constants\_mc.py} & \texttt{results\_order2\_constants.txt}\\
\Cref{thm:ec}, \cref{tab:ec_single} & \texttt{sdgd\_global.py}, \texttt{analyze\_global.py} & \texttt{results\_global.txt}\\
\Cref{prop:hyperbolic}, \cref{tab:ec_curv}, \cref{fig:ec} & \texttt{ec\_curvature\_check.py} & \texttt{results\_ec\_curv0.txt}, \texttt{results\_ec\_curv2.txt}\\
\Cref{prop:edgemetric}, \cref{tab:ec_edge}, \cref{fig:edgemetric} & \texttt{edge\_metric.py}, \texttt{edge\_metric2.py}, \texttt{ec\_edge\_check.py} & \texttt{edge\_constants.json}, \texttt{results\_ec\_edge0.txt}, \texttt{results\_ec\_edge2.txt}\\
\Cref{tab:size_steps,tab:size_final}, \cref{fig:size} & \texttt{sim\_multiscale.py}, \texttt{sim\_ms\_edge.py}, \texttt{size\_csr\_proj.py}, \texttt{size\_final.py} & \texttt{results\_multiscale.txt}, \texttt{results\_ms\_edge*.txt}, \texttt{results\_size\_csr\_proj.txt}, \texttt{results\_size\_final.txt}, \texttt{results\_size\_theory\_complete.txt}\\
\Cref{tab:power_csr}, \cref{fig:power}(a) & \texttt{sdgd\_power.py}, \texttt{power\_ms\_edge.py}, \texttt{power\_combo.py}, \texttt{power\_refine.py} & \texttt{results\_power*.txt}\\
\Cref{tab:level_trend,tab:power_trend}, \cref{fig:power}(b) & \texttt{sim\_inhom.py}, \texttt{sim\_kinhom\_refit.py}, \texttt{scan\_compare.py} & \texttt{results\_inhom\_sim.txt}, \texttt{results\_kinhom\_refit.txt}, \texttt{results\_scan\_compare.txt}\\
\Cref{tab:shapes}, \cref{fig:shapes}, signs of \cref{prop:sign} & \texttt{order2\_battery.py}, \texttt{order2\_vs\_global.py}, \texttt{order2\_sign.py}, \texttt{scan\_compare.py} & \texttt{results\_order2\_*.txt}, \texttt{results\_scan\_compare.txt}\\
Diagnostics, \cref{fig:grid} & \texttt{diag\_tail.py}, \texttt{diag\_grid.py}, \texttt{diag\_refine.py}, \texttt{diag\_inhom.py} & \texttt{results\_grid.txt}, \texttt{results\_refine.txt}\\
\Cref{tab:real_csr}, \cref{fig:real_csr} & \texttt{apply\_real.py}, \texttt{apply\_real2\_en.py} & \texttt{results\_real.json}, \texttt{results\_real2\_en.txt}\\
\Cref{tab:real_inhom}, \cref{fig:real_inhom} & \texttt{apply\_inhom\_en.py} & \texttt{results\_inhom\_real\_en.txt}, \texttt{results\_inhom\_real\_en.json}\\
Competing methods & \texttt{competitors.py}, \texttt{scan\_compare.py} & --\\
\bottomrule
\end{tabularx}
\end{table}